\documentclass[a4paper, 11pt]{article}
\pdfoutput=1
\usepackage{jheppub}
\makeatletter
\def\@fpheader{}
\makeatother

\usepackage{graphicx,wrapfig,float,slashed}
\usepackage{bm}
\usepackage{amsmath,amssymb,dsfont,epsfig,graphicx}
\usepackage{mathtools} % loads amsmath
\usepackage{multirow,slashed}
\usepackage{blkarray}
\usepackage{epstopdf}
\usepackage{ragged2e}
\usepackage[utf8]{inputenc}
\usepackage{cancel}
\usepackage[usenames,dvipsnames,table]{xcolor}
\usepackage[toc]{appendix}
\usepackage[normalem]{ulem}
\usepackage{enumitem}
\usepackage[font=small,skip=1pt]{caption}
\allowdisplaybreaks
\usepackage{pifont}
\usepackage{subcaption}
\usepackage{footnote}
\usepackage{arydshln}
\usepackage[capitalise]{cleveref}
  \crefname{equation}{Eq.}{Eqs.}
  \crefname{figure}{Fig.}{Figs.}
  \crefname{table}{Table}{Tables}
  \crefname{section}{Sec.}{Secs.}
  \crefname{subsection}{Sec.}{Secs.}
  \Crefname{section}{Section}{Sections}
  \Crefname{subsection}{Section}{Sections}

\usepackage{tikz}
\usetikzlibrary{calc}
\usepackage{feynmp-auto}
\newcommand{\feynwidth}{120}    % width for Feynman diagrams
\newcommand{\feynheight}{80}    % height for Feynman diagrams

\newcommand{\beq}{\begin{eqnarray}}% can be used as {equation}
\newcommand{\eeq}{\end{eqnarray}}

\graphicspath{{figures}{figures_Effs}}

\newcommand{\su}{\widetilde{u}}
\newcommand{\sd}{\widetilde{d}}
\newcommand{\sq}{\widetilde{q}}

\newcommand{\Lum}{\mathcal{L}}
\newcommand{\sqbar}{\widetilde{q}^*}
\newcommand{\subar}{\widetilde{u}^*}

\newcommand{\qcdp}{\text{QCD}^\prime}
\newcommand{\zpp}{0^{++}}

\newcommand{\keV}{~\text{keV}}
\newcommand{\MeV}{~\text{MeV}}
\newcommand{\GeV}{~\text{GeV}}
\newcommand{\TeV}{~\text{TeV}}

\newcommand{\ifb}{~\text{fb}^{-1}}

\newcommand{\tanb}[1][]{\tan^{#1}\beta}

\newcommand{\BR}{\text{BR}}
\newcommand{\MET}{\slashed E_T}

\begin{document}
%%%%%%%%%%%%%%%%%%%%%%%%%

%%%%%%%%%%%%%%%%%%%%%%%%%%%%%%%%%%%%%%%%%%%%%%%%%%%%%%%%%%%%%%%%%%%%%%%%%%%%%%%%%%%%%%%%%%%%%%%%%%%%%%%%%%%%%%%%%%%
\title{Semi-visible Emerging Jets from Natural Quirks}
\author[1]{Joshua Forsyth,}
\emailAdd{jdfors21@byu.edu}
\author[2]{Matthew Low,}
\emailAdd{matthew.w.low@pitt.edu}
\author[1]{Carson Tenney,}
\emailAdd{catenney@student.byu.edu}
\author[1]{and Christopher B. Verhaaren}
\emailAdd{verhaaren@physics.byu.edu}
\affiliation[1]{Department of Physics and Astronomy, Brigham Young University, Provo, UT, 84602, USA}
\affiliation[2]{Pittsburgh Particle Physics Astrophysics and Cosmology Center,
Department of Physics and Astronomy, University of Pittsburgh, Pittsburgh, PA, 15260, USA}

%%%%%%%%%%%%
\abstract{New particles at or below the TeV scale may still be discovered at the LHC if
their signals differ from current search targets. Some models of neutral
naturalness posit quark partners that carry
a hidden color and form quirky bound states. We study electrically neutral bound states, which produce showers of hidden glueballs.
The lightest glueballs travel a measurable distance before decaying to Standard Model
particles, while heavier ones escape the detector. Showers of this kind are classified as semi-visible emerging jets, and are missed by most current LHC searches. We outline strategies that may enable the high-luminosity LHC to discover neutral bound states of natural quirks up to masses of $1$\textendash$1.6\TeV$.}
%%%%%%%%%%%%
%\keywords{Beyond the Standard Model, Neutral Naturalness, Dark Matter}

\preprint{}
\arxivnumber{}
%%%%%%%%%%%%%
%\toccontinuoustrue

\flushbottom
\maketitle
\flushbottom
%%%%%%%%%%%%

\section{Introduction}
\label{sec:intro}

The Large Hadron Collider (LHC) was built to complete the Standard Model (SM) and search beyond it. The discovery of the Higgs
boson~\cite{ATLAS:2012yve,CMS:2012qbp} and of dozens of new
hadrons~\cite{LHCb-FIGURE-2021-001-report}, together with precise measurements of SM masses and couplings, demonstrates its power to pick out rare signals from complicated collider events. As important as these results are, evidence for physics beyond
the SM (BSM) has not yet been confirmed. 

One possible explanation is that new states are already being produced at the LHC but lead to signatures that conventional searches are not designed to see. Hidden sectors whose particles decay to SM states only after traveling macroscopic distances are a well-motivated example, and they have driven a broad search program for long-lived particles (LLPs)~\cite{Alimena:2019zri,Lee:2018pag}. Natural quirks, which arise in models that address the naturalness of the Higgs mass, are another example and the focus of this work. These interesting particles largely fall outside existing search programs. We show that a recently proposed search strategy can substantially extend the discovery potential of the high-luminosity LHC (HL-LHC) for these signatures.

Hidden sectors with their own confining dynamics, or hidden valleys~\cite{Strassler:2006im}, can produce showers of hidden hadrons. The particular collider signatures of these hadrons, and so the most effective ways to search for them,
depend on how they decay. If only a fraction of them decay visibly, and they do so promptly, the result is a semi-visible jet~\cite{Cohen:2015toa}, which has been sought by CMS~\cite{CMS:2021dzg} and ATLAS~\cite{ATLAS:2023swa}. If they all decay visibly, but at macroscopic
distances, the jet emerges from many displaced vertices~\cite{Schwaller:2015gea}. Emerging jets have also been sought by CMS~\cite{CMS:2018bvr,CMS:2024gxp} and
ATLAS~\cite{ATLAS:2025lfx,ATLAS:2025bsz}. 

Displaced hadronic decays more generally are
sought in the inner
detector~\cite{ATLAS:2023oti,CMS:2018tuo,CMS:2020iwv,CMS:2021tkn,CMS:2024trg,CMS:2024xzb,CMS:2025qkk},
the calorimeters~\cite{ATLAS:2022zhj}, and the muon
system~\cite{ATLAS:2022gbw,ATLAS:2025pak,CMS:2021juv,CMS:2024bvl}.
See~\cite{CMS:2024zqs} for a review of CMS dark-sector searches. Each of these
searches targets one feature of a hidden shower, either its invisible component or its
displaced decays. In this work we consider the showers of hidden gluons that are produced by the decay of a quirky bound state. These showers produce semi-visible emerging jets because the lightest glueballs decay at macroscopic distances while heavier, collider-stable glueballs pass out of the detector.

Though aspects of these glueball jets have been recognized for some time~\cite{Carlson:1991zn,Burdman:2008ek,Chacko:2015fbc,Batz:2023zef}, their overlap with the above jet signatures has not been emphasized. Consequently, a recent collider analysis of search strategies for semi-visible emerging jets (SVEJs)~\cite{Carrasco:2025bct} did not consider glueballs. It focused instead on dark pions produced through a $Z'$. That pioneering study outlined strategies that can be used effectively to find SVEJs of dark pions, but it is not clear that the same methods apply to hidden glueball jets. 

The glueball and pion jets differ in several relevant ways. First, the decaying glueball has mass $m_0\approx6.8\Lambda'$~\cite{Teper:1998kw,Morningstar:1999rf}, where $\Lambda'$ is the confinement scale of the new force, while the decaying pions of the benchmark of~\cite{Carrasco:2025bct} have $m_\pi=0.6\Lambda'$. For a given confinement scale and starting energy, a shower then produces more pions than glueballs. 

The second, related point is that there are 11 species of detector-stable glueballs~\cite{Juknevich:2009ji,Morningstar:1999rf}, many of which have nonzero spin. Altogether, 49 glueball degrees of freedom are stable and only one decays. In contrast, the decaying hidden pions lie along the diagonal of an $N_F\times N_F$ flavor matrix, while the other entries are stable~\cite{Carrasco:2025bct}. There are therefore $N_F-1$ times as many stable pions as decaying pions, and for a five-flavor benchmark one fifth of the states can decay.

A third significant difference is that the stable glueballs are heavier than the one that decays, by factors of about 1.4 to 2.8~\cite{Morningstar:1999rf}. Although there are many more stable glueball degrees of freedom, each is somewhat less likely to be produced in the dark shower. In contrast, the stable and unstable pions all have the same mass. There are relatively fewer stable pion states, but they are as easy to make as the decaying states. 

Finally, the dark pions that do decay into SM states do so into light quark flavors. In contrast, the glueballs decay like a SM Higgs of that mass, and so primarily decay into heavy flavors. The detector response to light-flavor jets can differ greatly from heavy-flavor jets. In short, a SVEJ of glueballs cannot be compared with a SVEJ of pions in a simple way. This is why we perform a direct simulation of the SVEJ method for the motivated glueball scenario.

The quirky glueball jets we consider arise naturally in solutions to the electroweak hierarchy problem~\cite{Craig:2022eqo} based on neutral naturalness~\cite{Batell:2022pzc}. In
these symmetry-based solutions the partners of the SM quarks, which cancel the
quadratic corrections to the Higgs mass, carry no SM color. Typically, they are instead
charged under a hidden SU(3) whose coupling is tied to the SM value near a few TeV.

Depending on the model, these partners may be neutral under all SM gauge
groups~\cite{Chacko:2005pe,Craig:2015pha,Cohen:2018mgv,Cheng:2018gvu}, or they may
carry electroweak charge, as in folded supersymmetry (SUSY)~\cite{Burdman:2006tz} and
the quirky little Higgs~\cite{Cai:2008au}. In the latter case LEP searches exclude electrically
charged states below roughly $100\GeV$~\cite{Egana-Ugrinovic:2018roi}. With no light
states carrying the hidden color, its coupling grows faster than that of QCD, and the hidden sector
confines at a few GeV~\cite{Curtin:2015fna},\footnote{Variations such as spontaneous
breaking of the hidden color group~\cite{Batell:2020qad} can change this.} far below the
partner masses. Consequently, partners produced in pairs stay bound to each other by
a string of hidden color flux. Such particles are called quirks~\cite{Kang:2008ea}, and at such
confinement scales their bound states appear point-like on the length scales relevant for collider
tracking. 

Quirks with lower confinement scales have longer strings, and collider
studies of that regime have proposed searches for unusual
tracks~\cite{Knapen:2017kly,Farina:2017cts,Li:2020aoq,Sha:2024hzq,CidVidal:2020okg} and
other distinctive signatures~\cite{Evans:2018jmd,Li:2019wce,Feng:2024zgp,Curtin:2025ngf}.
FASER has recently performed the first dedicated search for quirks at the
LHC~\cite{FASER:2026fsy}, and a CMS search for heavy stable charged particles has been
reinterpreted for quirks with a full detector simulation~\cite{Vami:2026hfz}. Quirks also have interesting cosmological implications. In
minimal quirk models, hidden glueballs produced in the early universe are long-lived, and
observations of big-bang nucleosynthesis, the cosmic microwave background, and other signals then require a reheat temperature below
about $100\GeV$ for confinement scales below about a GeV~\cite{Asadi:2025btr}. The
confinement scales we consider are larger. More generally, confining hidden sectors with
heavy constituents and glueballs can set the abundance of dark
matter~\cite{Kribs:2009fy,Asadi:2021pwo,Asadi:2021yml,Asadi:2022vkc,McKeen:2024trt,Asadi:2026mip}.

The gap between the quirk masses and the confinement scale makes glueballs the lightest hidden-sector bound states~\cite{Teper:1998kw,Morningstar:1999rf,Lucini:2010nv,Athenodorou:2021qvs}. The
lightest, with $J^{PC}$ of $\zpp$, can mix with the Higgs and decay into SM particles after traveling a macroscopic distance~\cite{Juknevich:2009gg}. In several realizations of neutral naturalness the coupling of the Higgs to the hidden gluons arises from top-partner loops, and glueball signatures have been proposed as discovery channels for these frameworks~\cite{Craig:2015pha,Curtin:2015fna,Csaki:2015fba,Chacko:2015fbc}. 

The specific scenario we consider in this work is a simplified model of scalar quirks
(``squirks'') charged under a hidden SU(3), which is motivated by folded SUSY~\cite{Burdman:2006tz,Craig:2014fka,Cohen:2015gaa,Gherghetta:2016bcc} and
similar constructions~\cite{Cai:2008au,Martin:2010kk,Cheng:2018gvu,Cheng:2019yai,Ahmed:2020hiw,Li:2021tsy,Barela:2023exp,Li:2023jrt}. In contrast to~\cite{Forsyth:2025wks}, which studied the electrically charged bound states, we focus on the electrically neutral bound state, $\Psi_0$. This primarily decays into a shower of hidden glueballs, producing the displaced decays and missing energy of a SVEJ. Although our numerical results are specific to this model, we expect many of the qualitative conclusions to hold more generally.

Because $\Psi_0$ decays almost exclusively into hidden gluons, it offers no visible, prompt
signal for simple triggering. Instead, the whole signal must be built from the
displaced decays of the hidden shower. In the following section, \cref{sec:signal-model},
we review the dynamics of the squirk bound state, define the model, and describe the
signature it produces. In \cref{sec:existing-searches} we determine whether existing
resonance and missing-energy searches already bound this construction, and in \cref{sec:llp-searches}
we apply existing searches for LLPs to it. \Cref{sec:svej-search} adapts the SVEJ
selection to glueball jets, gives the discovery reach at the HL-LHC, and discusses how the selection could
be improved for signals of this kind. We conclude in \cref{sec:conclusion}.

%%%%%%%%%%%%%%%%%%%%%%%%%%%%%%%%%%%%%%%%%%%%%%%%%%%%%%%%%%%%%%%%%%%%%%%%%
\section{Signal Model}
\label{sec:signal-model}

This section reviews quirk bound-state dynamics, from production through
de-excitation. We define a simplified squirk model and
describe the decays of neutral bound states. We review decays into hidden gluons, which hadronize into
glueballs, and the collider signatures that result.

%%%%%%%%%%%%%%%%%%%%%%%%%%%%%%%%%%%%%%%%%%%%%%%%%%%%%%%%%%%%%%%%%%%%%%%%%
\subsection{Quirks}
\label{sec:quirks}

Quirks are particles charged under a confining gauge group whose confinement scale,
$\Lambda'$, lies far below their masses~\cite{Okun:1979tgr,Okun:1980mu,Kang:2008ea}.
Like a quark and an antiquark in QCD, a quirk and an antiquirk at separations $r$ large compared with $1/\Lambda'$ experience a linear
potential,
\begin{equation}
V(r)\approx\sigma r~, \label{e.V}
\end{equation}
where the string tension is $\sigma\approx3.6\Lambda^{\prime\,2}$~\cite{Lucini:2004my,Teper:2009uf}.
This string is a tube of gauge flux that stretches between the two particles and pulls them together with a constant force.

In QCD, however, the pair does not remain bound in this way. Once the quarks reach such separations, light quark--antiquark pairs, with masses below the confinement scale, are created from the vacuum and break the flux tube. The string then fragments into QCD hadrons.

In quirk models no states charged under the hidden group are lighter than its confinement scale, and string breaking by pair creation is exponentially suppressed. Therefore, a quirk pair remains joined by an unbroken string of hidden gauge flux. When this string is macroscopic, the quirks leave unusual
tracks~\cite{Knapen:2017kly,Farina:2017cts,Li:2020aoq,Sha:2024hzq} and other distinctive
signatures~\cite{Evans:2018jmd,Li:2019wce,Feng:2024zgp}. For the confinement scales $\Lambda'$ of
interest here (associated with models that ensure the Higgs mass is natural) the string is microscopic. Even these short strings affect the phenomenology of the bound states in striking ways. For instance, in highly excited states the constituents are unlikely to annihilate~\cite{Kang:2008ea,Evans:2018jmd}. As they oscillate back and forth they radiate soft photons until they reach their ground state, and then annihilate promptly. How quickly this happens determines whether the bound state decays close to the collision point. We simulate these processes with a semi-classical, spin-independent analysis, similar to~\cite{Kang:2008ea,Harnik:2008ax,Forsyth:2025wks}.

At a collider a pair of quirks with masses $m_1$ and $m_2$ and electric charges $Q_1$ and $Q_2$ is produced through the
Drell--Yan process at essentially zero separation.\footnote{Any energy stored in the
string at production is small compared with the kinetic energy unless the pair is
produced near threshold.} We write $M=m_1+m_2$ for the total mass and $\Delta=m_1-m_2$
for the mass splitting. In the center-of-momentum (CM) frame of the pair, where the
total energy is $E_\text{CM}$, each quirk starts with momentum
\begin{equation}
    p(0)=\frac{E_\text{CM}}{2}\sqrt{1-\frac{M^2+\Delta^2}{E_\text{CM}^2}+\frac{M^2\Delta^2}{E_\text{CM}^4}}~.
\end{equation}
Its momentum then changes according to
\begin{equation}
\frac{dp}{dt}=-\sigma~, \label{e.N2}
\end{equation}
producing an oscillating state with angular frequency
\begin{equation} \label{e.omega}
    \omega=\frac{\pi\sigma}{2p}
    \approx 1.8\pi\frac{\Lambda^{\prime\,2}}{p}
    \approx 283~\text{MeV} \left(\frac{\Lambda^{\prime}}{5~\text{GeV}}\right)^2\left(\frac{500~\text{GeV}}{p}\right).
\end{equation}

The accelerating charges radiate photons, with energies sharply peaked at the angular
frequency~\cite{Harnik:2008ax}. These photons are soft compared with the energy of the
pair. Little energy is lost in any one period, so the period above remains a good
estimate. The force of \cref{e.N2} gives each quirk the acceleration
\begin{equation}
    a(t)=\frac{\sigma}{m_q}\left( 1-v^2 \right)^{3/2}~.
\end{equation}
The radiated power is given by the Li\'{e}nard 
formula,
\begin{equation}
    \mathcal{P}_q=\frac{2Q_q^2\alpha\sigma^2}{3m_q^2}~.
\end{equation}
The total power, $\mathcal{P}=\mathcal{P}_{q_1}+\mathcal{P}_{q_2}$, is constant in time,
so the energy lost over one period is
\begin{align}
    E_\text{period}=\mathcal{P}\,T
    &= \frac{8 \alpha \sigma p}{3}
    \left( \frac{Q_1^2}{m_1^2}+\frac{Q_2^2}{m_2^2} \right) \nonumber\\
    &= \frac{32 \alpha \sigma p}{3 M^2}
    \left[ \left(\frac{Q_1}{1+\frac{\Delta}{M}}\right)^2
    +\left(\frac{Q_2}{1-\frac{\Delta}{M}}\right)^2 \right]~.
\end{align}

The pair keeps radiating until it reaches its ground state, whose energy in the CM
frame is essentially its total mass, $M$. Energy conservation fixes the total energy radiated,
$E_\text{rad}\approx E_\text{CM}-M$, whatever path the pair takes to get there. The time
this requires is
\begin{equation}
    t_\text{de-excite}\sim\frac{E_\text{CM}-M}{\mathcal{P}}
    =\frac{3M^3}{8\alpha\sigma^2}
    \frac{\left(\frac{E_\text{CM}}{M}-1\right)
    \left(1-\frac{\Delta^2}{M^2}\right)^2}
    {Q_1^2\left(1-\frac{\Delta}{M}\right)^2 + 
    Q_2^2\left(1+\frac{\Delta}{M}\right)^2}~. \label{e.t_dE}
\end{equation}

The bound states studied in this paper consist of a squirk and its antiparticle, so
$m_1=m_2=M/2$ and $Q_1=-Q_2= Q$, with $\Delta=0$. The initial momentum and the de-excitation time are then 
\begin{equation}
    p(0)=\frac{E_\text{CM}}{2}\sqrt{1-\frac{M^2}{E_\text{CM}^2}}~,
    \qquad
    t_\text{de-excite}\sim\frac{3M^3}{16 Q^2 \alpha\sigma^2}
    \left(\frac{E_\text{CM}}{M}-1\right)~. \label{e.t_dE0}
\end{equation}
For $1\keV\lesssim\Lambda'\lesssim1\MeV$ the string reaches mesoscopic lengths, and the de-excitation must be followed carefully in time. For
still smaller $\Lambda'$ the string is macroscopic.
Over our parameter space $\Lambda'$ lies between about $1.5$ and $8\GeV$, as discussed in \cref{sec:glueballs}, and the string is microscopic. The de-excitation time is below $2\times10^{-14}$~s for every
event, and far shorter over most of the parameter space. De-excitation is therefore prompt. 

Because the photons are radiated symmetrically in the CM frame, they carry away no net
momentum, and the ground state keeps the velocity of the pair. Its four-momentum
in the laboratory frame is that of the pair rescaled to the ground-state mass,
\begin{equation}
  p_{(0)} = \frac{M}{E_\text{CM}}\, p_\text{pair}~. \label{eq:ground-reconstruction}
\end{equation}
This boost sets the laboratory decay lengths of the glueballs in what follows. Event
generators do not model these bound-state dynamics, so we take $p_\text{pair}$ from
events of electroweak squirk production simulated with MadGraph~\cite{Alwall:2014hca} and apply \cref{eq:ground-reconstruction} to each event.

%%%%%%%%%%%%%%%%%%%%%%%%%%%%%%%%%%%%%%%%%%%%%%%%%%%%%%%%%%%%%%%%%%%%%%%%%
\subsection{Squirk Model}
\label{sec:neutral-motivation}

In this work we use a simple extension of the SM with one generation of squirks,
whose gauge charges are listed in \cref{t.quantumNumbers}. These states resemble a
generation of the folded squarks of folded SUSY. Importantly, they are neutral under SM
color but charged under a separate, confining SU(3$)_\qcdp$.
%------------------------------------------------
\begin{table}[h]
\centering
\begin{tabular}{c|cccc}
    & $\text{SU}(3)_{\qcdp}$ & $\text{SU}(3)_c$ & $\text{SU}(2)_L$ & $\text{U}(1)_Y$ \\
    \hline
    $\widetilde{Q}$ & {\bf 3} & {\bf 1} & {\bf 2} & $1/3$ \\
    $\widetilde{U}$ & $\mathbf{\bar{3}}$ & {\bf 1} & {\bf 1} & $-4/3$ \\
    $\widetilde{D}$ & $\mathbf{\bar{3}}$ & {\bf 1} & {\bf 1} & $2/3$ \\
\end{tabular}
\caption{Squirk quantum numbers.
\label{t.quantumNumbers}}
\end{table}
%------------------------------------------------

The doublet $\widetilde{Q}$ contains the left-handed states $\su_L$ and $\sd_L$, while
$\widetilde{U}$ and $\widetilde{D}$ contain the right-handed states $\su_R$ and $\sd_R$.
The up-type states mix through the mass matrix
\begin{equation}
    m_{\su}^2 =
    \begin{pmatrix}
        m_{\widetilde{Q}_1}^2 + m_u^2 + D_{\su_L} & m_u X_u \\
        m_u X_u^* & m_{\widetilde{U}_1}^2 + m_u^2 + D_{\su_R}
    \end{pmatrix}~,
\end{equation}
where the $m_i$ are the masses of the respective fields, $X_u$ is a mixing term that
comes from interactions with the Higgs, and the $D$-terms are
\begin{align}
    D_{\su_L} &=
    \left(\frac{1}{2}-\frac{2}{3}s_W^2\right)m_Z^2\cos{2\beta}~,&
    D_{\su_R} &=
    \frac{2}{3}m_Z^2s_W^2\cos{2\beta}~.
\end{align}
Here $s_W\equiv\sin\theta_W$ is the sine of the weak mixing angle, and $\beta$ sets the
ratio of the vacuum expectation values of the two Higgs doublets, as in supersymmetric
theories. The down-type states have a mass matrix of the same form, with the $u$ and
$U$ subscripts replaced by $d$ and $D$ and with the $D$-terms
\begin{align}
    D_{\sd_L} &=
    -\left(\frac{1}{2}-\frac{1}{3}s_W^2\right)m_Z^2\cos{2\beta}~,&
    D_{\sd_R} &=
    \frac{1}{3}m_Z^2s_W^2\cos{2\beta}~.
\end{align}

The lighter up-type mass eigenstate is in general a mixture of the two,
\begin{equation}
  \su_1 = \cos\theta_u\,\su_L + \sin\theta_u\,\su_R~,
\end{equation}
and the bound state we study is the electrically neutral pair formed by this state and
its antiparticle, $\Psi_0=\su_1\su_1^*$, with mass $M=2m_{\su_1}$. We present results in
the two limits of the mixing,
\begin{equation}
  \Psi_{0,L} = \su_L \subar_L
  \qquad \text{and} \qquad
  \Psi_{0,R} = \su_R \subar_R~,
\end{equation}
which arise when $X_u$ is negligible and either $m_{\widetilde{Q}_1}\ll m_{\widetilde{U}_1}$
or $m_{\widetilde{U}_1}\ll m_{\widetilde{Q}_1}$. Our analysis uses $\Psi_{0,R}$, and
$\Psi_0$ without an $L$ or $R$ subscript means $\Psi_{0,R}$. We show $\Psi_{0,L}$ for comparison. In
the left-handed limit the doublet partner $\sd_L$ is also light, and the $D$-terms fix
its splitting from $\su_L$, $m_{\su_L}^2-m_{\sd_L}^2\approx m_W^2\cos2\beta$.

\begin{figure}[bh]
    \centering
    \begin{fmffile}{production_neutral}
        \begin{fmfgraph*}(\feynwidth,\feynheight)
        \fmfleft{i1,i2}
        \fmfright{o1,o2}
        \fmf{fermion}{i2,v1,i1}
        \fmf{boson,label=$\gamma/Z$}{v1,v2}
        \fmf{scalar}{o1,v2,o2}

        % labels
        \fmfv{label=$\overline{q}$,label.dist=0.5,label.angle=135}{i1}
        \fmfv{label=$q$,label.dist=0.5,label.angle=-135}{i2}
        \fmfv{label=$\sqbar$,label.dist=0.5,label.angle=45}{o1}
        \fmfv{label=$\sq$,label.dist=0.5,label.angle=-45}{o2}
        \end{fmfgraph*}
    \end{fmffile}
  \caption{Tree-level production of the squirk pair that forms $\Psi_0$.}
  \label{f.production}
\end{figure}
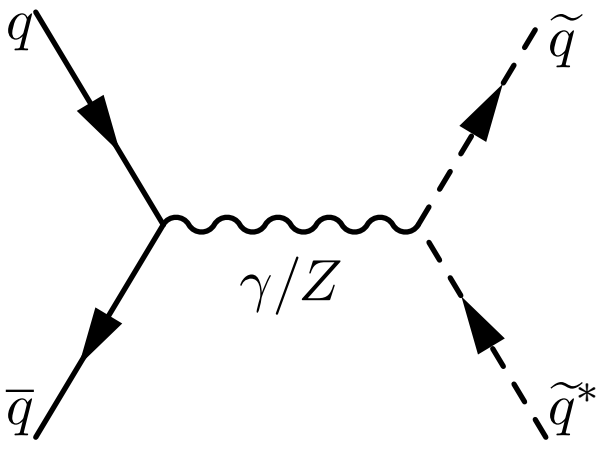

\begin{figure}[htpb]
  \centering
  \includegraphics[width=0.495\textwidth]{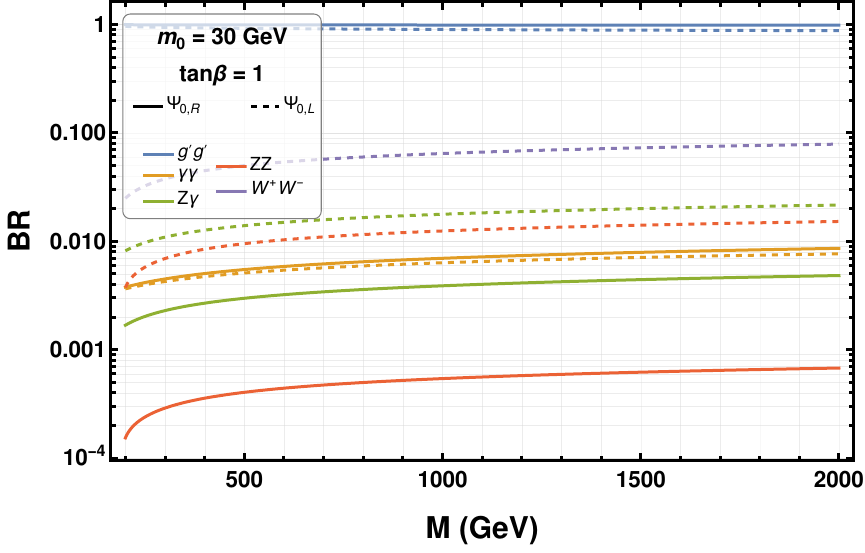}\hfill
  \includegraphics[width=0.495\textwidth]{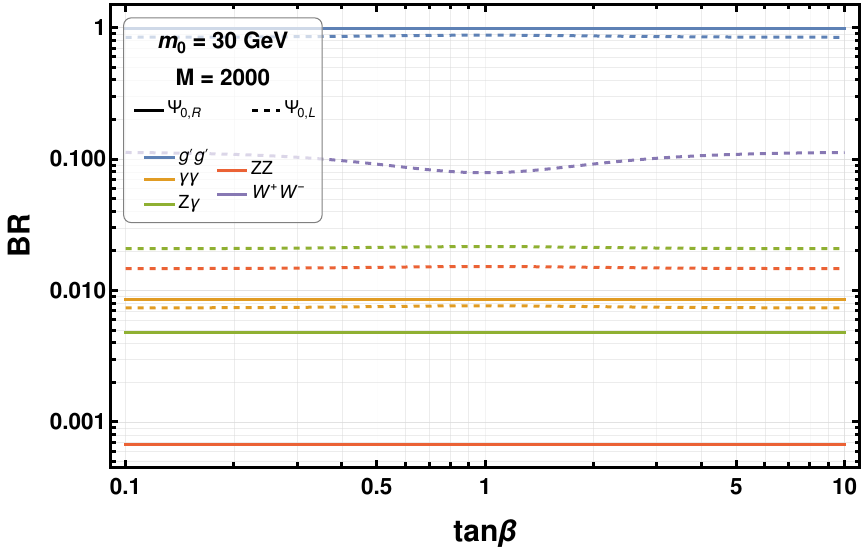}
  \caption[Branching ratios for right- and left-handed $\Psi_0$.]{\label{fig:BRs_Psi0}
  Branching ratios for both right- and left-handed $\Psi_0$ for glueball mass
  $m_0=30\GeV$, as functions of the mass $M$ (left) and of $\tanb$ (right).}
\end{figure}

Squirk pairs are produced at hadron colliders at tree level through an $s$-channel
photon or $Z$, as shown in \cref{f.production}. We compute the hadronic cross section at leading order
with MadGraph~\cite{Alwall:2014hca}. Figure~\ref{fig:BRs_Psi0} compares the branching ratios (BRs) of $\Psi_{0,L}$ and
$\Psi_{0,R}$ as functions of $M$ and $\tanb$, computed from the widths collected in
\cref{app:widths}. Both states decay almost exclusively into $g'g'$.
The $\Psi_{0,L}$ can also go into $W^+W^-$, with a BR of about $10\%$, while $\Psi_{0,R}$ does not couple to the $W$. The slight dependence on $\tanb$ in the right panel enters through the splitting between
$\su_L$ and $\sd_L$. 

%------------------------------------------------
%------------------------------------------------

%%%%%%%%%%%%%%%%%%%%%%%%
%%%%%%%%%%%%%%%%%%%%%%%%

We are interested in the hidden glueball jets as a discovery channel. Therefore, we focus on $\Psi_{0,R}$, which decays into hidden gluons more than 99\% of the time. This state couples more weakly to the $Z$, so its production rate is the smaller of the two, and the event
yields of \cref{sec:svej-reach,sec:atlas-results} are smaller as well. For both bound-state types the rate into the cleanest visible mode,
$\sigma(pp\to\Psi_0)\times\BR(\Psi_0\to\gamma\gamma)$, lies below current diphoton
resonance limits for $M\gtrsim200\GeV$, as we show in \cref{sec:resonance-bounds}. The HL-LHC could probe $\Psi_{0,L}$ in this mode at low mass, but not $\Psi_{0,R}$. The $\Psi_{0,R}$ state is therefore the harder of the two to discover, and its discovery must be sought through the $g'g'$
channel.

%%%%%%%%%%%%%%%%%%%%%%%%%%%%%%%%%%%%%%%%%%%%%%%%%%%%%%%%%%%%%%%%%%%%%%%%%
\subsection{Hidden Gluons and Glueballs}
\label{sec:glueballs}

Shortly after $\Psi_0$ reaches its ground state, its constituents annihilate on the timescale $t_\text{ann}=\Gamma_\text{T}^{-1}$, where $\Gamma_\text{T}$ is its total width. As an $s$-wave color singlet with no electric charge, $\Psi_0$ decays
predominantly into two hidden gluons.\footnote{
  This is analogous to para-positronium, the spin-singlet bound state of an electron
  and a positron, which decays into two photons.}
Because the $g'g'$ channel proceeds through the hidden strong
coupling, it is far faster than the electroweak decays of the charged
states $\Psi_\pm$. Its width scales
as~\cite{Martin:2008sv}
\begin{equation}
  \Gamma(\Psi_0\to g'g')\propto\frac{\alpha'^2|R(0)|^2}{M^2}\sim\alpha'^5M~,
\end{equation}
where $R(0)$ is the radial wavefunction of the Coulombic ground state at the
origin, $|R(0)|^2\propto(\alpha'M)^3$ (\cref{e.width_gg,e.R0} of
\cref{app:widths}). Across the parameter space
considered here this gives $t_\text{ann}\sim10^{-23}$--$10^{-22}$~s.
%, hundreds to thousands of times shorter than the electroweak annihilation of the lightest $\Psi_\pm$ states, about $10^{-19}$~s~\cite{Forsyth:2025wks}. 
The annihilation time is nearly independent of
$M$, since $\alpha'$ decreases as $M$ grows, and it shortens as $m_0$ increases,
since a larger $m_0$ means a larger $\alpha'$. Even at the largest boosts, the ground
state travels less than $10^{-13}$~m before it decays. Therefore, we treat the decay
as instantaneous.\footnote{
  Annihilation this fast could also compete with de-excitation from excited
  $s$-wave levels. We assume, following~\cite{Kang:2008ea}, that the bound
  state spends nearly all of its de-excitation time in high-angular-momentum
  states that cannot annihilate, so annihilation from excited levels is
  negligible.}

Each $g'$ from the $\Psi_0$ decay carries an energy of about $M/2\gg m_0$ in the
$\Psi_0$ rest frame. These gluons shower, producing more hidden gluons, and then hadronize into jets of glueballs. We model the shower and the hadronization with the HiddenGlue
module~\cite{Batz:2023zef} of Pythia~8.3~\cite{Bierlich:2022pfr}, which builds upon~\cite{Curtin:2022tou}. We emphasize the contrast between this glueball signal and the soft $g'$ radiated alongside $\Psi_\pm$ in
Ref.~\cite{Forsyth:2025wks}, which could only form a single glueball. In that case, the prompt $W\gamma$ or $WZ$ resonance from $\Psi_\pm$
decay served as the trigger, and the long-lived $\zpp$ from the glueball supplied a displaced vertex (DV). The $\Psi_0$ decays almost exclusively into $g'g'$
(\cref{fig:BRs_Psi0}), so it offers no prompt visible resonance to trigger on. Its
signal is carried entirely by the hidden shower, which typically includes at least
one $J^{PC}=\zpp$ state.

The $\zpp$ glueball is the lightest state of a pure SU(3) gauge theory, with mass $m_0\approx6.8\Lambda'$~\cite{Teper:1998kw,Morningstar:1999rf}. The spectrum of SU($N$) is similar for every $N$, with $\zpp$ as the lightest
state~\cite{Lucini:2004my,Lucini:2010nv,Athenodorou:2021qvs}. For the
GeV-scale confinement typical of neutral naturalness, $m_0$ is a few tens of GeV~\cite{Curtin:2015fna}.

Because the $\zpp$ has the quantum numbers of the Higgs boson, it can mix with it. Integrating out heavy
hidden-sector states that couple to both the Higgs and the hidden gluons~\cite{Juknevich:2009gg} generates the operator
\begin{equation}
  \mathcal{L}
  = \frac{\alpha'}{6\pi}\frac{y^2}{\mu^2}\,|H|^2 G^{(a)}_{\mu\nu}G^{(a)\mu\nu}
  = \frac{\alpha'}{6\pi}\frac{y^2}{\mu^2}\,vh\,G^{(a)}_{\mu\nu}G^{(a)\mu\nu}
    +\mathcal{O}(h^2)~.
\end{equation}
Here $h$ is the physical Higgs boson, $\langle H\rangle=v/\sqrt{2}$, and
$G^{(a)}_{\mu\nu}$ is the hidden-gluon field strength with coupling $\alpha'$. We
replace the model-dependent ratio $y^2/\mu^2$ with a dimensionless coupling $c_g$,
\begin{equation}
  \frac{y^2}{\mu^2} = \frac{c_g}{2v^2}~.
  \label{e.cgNorm}
\end{equation}
In folded SUSY the ratio is generated by the folded stops~\cite{Curtin:2015fna},
\begin{equation}
  \frac{y^2}{\mu^2} = \frac{m_t^2}{16v^2}
  \left( \frac{1}{m_{\tilde{t}_1}^2}+\frac{1}{m_{\tilde{t}_2}^2}
  -\frac{X_{\tilde{t}}}{m_{\tilde{t}_1}^2 m_{\tilde{t}_2}^2} \right),\label{e.cgDef}
\end{equation}
where $m_{\tilde{t}_i}$ are the masses of the two stop eigenstates and $X_{\tilde{t}}$ is the stop mixing. Folded stops of mass $2m_t$ with $X_{\tilde{t}}=0$ give
$c_g=1/16$~\cite{Forsyth:2025wks}, and heavier or more weakly coupled states give smaller values. Rather than relying on a specific model, we characterize the glueball sector by $m_0$ and $c_g$ alone, and we treat $c_g\le1/16$ as the motivated range.

Through this mixing, the $\zpp$ decays to the same final states as a SM-like Higgs boson of mass $m_0$, with width and proper decay length
\begin{equation}
  \Gamma(\zpp) = \frac{c_g^2}{v^2}
  \left[\frac{2.69\, m_0^3}{24\pi^2\left(m_h^2-m_0^2\right)}\right]^{2}
  \Gamma_h(m_0)~, \qquad
  c\tau(m_0,c_g) = \frac{\hbar c}{\Gamma(\zpp)}~.
  \label{eq:glueball-width}
\end{equation}
Here $m_h=125\GeV$, and $\Gamma_h(m_0)$ is the total width of a SM-like Higgs boson of mass $m_0$, which we take from HDECAY~6.61~\cite{Djouadi:1997yw,Djouadi:2018xqq}.
The $h$--$\zpp$ mixing angle is $c_g/v$ times the term in brackets,
$\theta=c_g\,\alpha' f_{\zpp}/[6\pi v(m_h^2-m_0^2)]$, where
$f_{\zpp}=\langle0|\mathrm{Tr}\,G_{\mu\nu}G^{\mu\nu}|\zpp\rangle$ is the glueball matrix element. The factor of two difference between $\mathrm{Tr}\,G_{\mu\nu}G^{\mu\nu}$ and
$G^{(a)}_{\mu\nu}G^{(a)\mu\nu}$ cancels the two in the denominator of~\eqref{e.cgNorm}.
We use the lattice-calculated value for $4\pi\alpha' f_{\zpp}=(2.69\pm0.27)\,m_0^3$~\cite{Meyer:2008tr}, which is consistent with the earlier $(3.14\pm0.83)\,m_0^3$~\cite{Chen:2005mg}.\footnote{Our simulation uses $2.68$, which changes $\Gamma(\zpp)$ by less
than $1\%$, well within the lattice uncertainty.} Because $\alpha'$ enters only through this lattice combination, no separate value of $\alpha'(m_0)$ is needed. The branching fractions are those of a SM-like Higgs boson of mass $m_0$.

\begin{figure}
    \centering
    \includegraphics[width=0.8\textwidth]{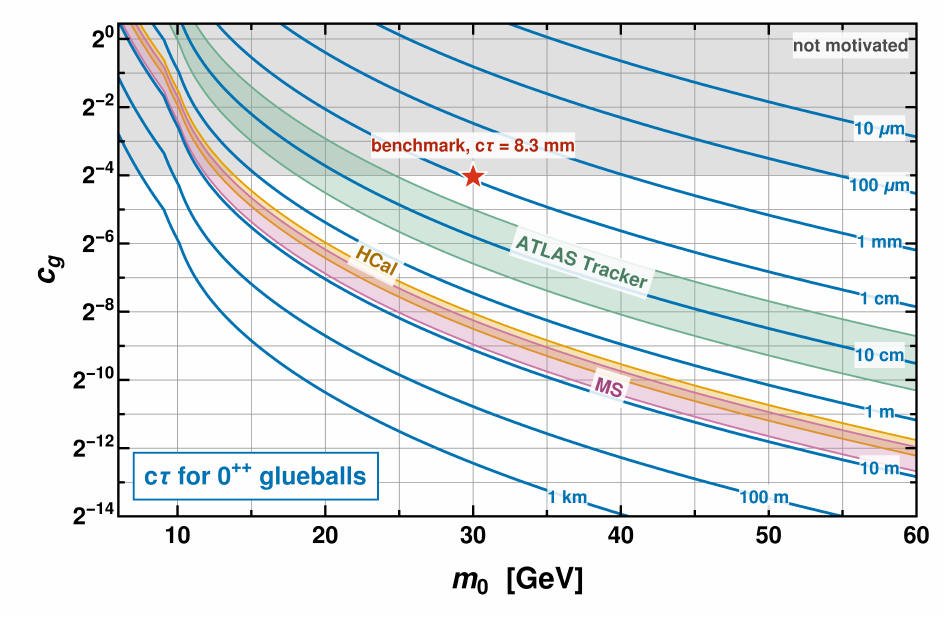}
	\caption[Decay length of $0^{++}$ glueball as function of $m_0$, $c_g$.]{Proper
 decay length $c\tau$ of the lightest glueball, $\zpp$, as a function of its
	mass $m_0$ and the Higgs-portal coupling $c_g$. Blue curves are contours of constant $c\tau$. The shaded bands mark the
	radial extent of the ATLAS inner tracker ($33$--$300$~mm), hadronic calorimeter
	(HCal, $2.25$--$4.25$~m), and muon spectrometer (MS, $3$--$8$~m). Boosts are ignored, so the bands are a reference scale
	rather than decay positions. The gray region, $c_g>1/16$, lies above our motivated range. Grid lines mark the values of $m_0$ and $c_g$
	that we simulate, and the star marks the benchmark point.}
    \label{f.glueballDecayLength}
\end{figure}

Figure~\ref{f.glueballDecayLength} shows $c\tau$ over the $(m_0,c_g)$ plane. The
decay length falls steeply with both $m_0$ and $c_g$. At $m_0=30\GeV$ and
$c_g=1/16$, for example, $c\tau\approx8$~mm (the starred benchmark point we use for comparison below), so these glueballs decay in the inner detector. Lighter or more weakly coupled glueballs decay in the calorimeters, in the muon spectrometer, or outside the detector. Different regions of the parameter space are therefore probed by
different displaced-decay searches, as discussed in \cref{sec:llp-searches,sec:svej-search}.

%%%%%%%%%%%%%%%%%%%%%%%%%%%%%%%%%%%%%%%%%%%%%%%%%%%%%%%%%%%%%%%%%%%%%%%%%
\subsection{Semi-Visible Emerging Jets}
\label{sec:svej-signature}

Schematically, the process we are considering is
\begin{equation}
  \underbrace{p p \;\to\; \su_R\subar_R}_\text{production} \;\to\;
  \underbrace{\Psi_0 \;\to\; g'g'}_\text{decay}
  \;
  \underbrace{\to\; n_{\zpp} \cdot (\zpp) \;+\;
  n_\text{heavy}\cdot(\text{stable glueballs})}_{\text{hidden shower}}~,
  \label{eq:neutral-chain}
\end{equation}
where $n_{\zpp}$ is the number of $\zpp$ glueballs and
$n_\text{heavy}$ is the number of heavier, collider-stable glueballs. Each $\Psi_0$ therefore yields two hidden-sector jets, one from each hidden gluon, whose light $\zpp$ glueballs can
travel macroscopic distances before decaying. Their decays produce collimated, low-multiplicity
hadronic vertices, accompanied by $\MET$ from the invisible part of the shower. A jet
whose hadronic energy appears away from the interaction point and carries an
irreducible invisible component is a semi-visible emerging jet, the signature
investigated in~\cite{Carrasco:2025bct} using a dark pion model. We show in \cref{sec:svej-search} that their selection, adapted to the $b$-quark decays of glueballs, is also effective for glueball jets. In contrast, we find in \cref{sec:llp-searches} that calorimeter-
and muon-spectrometer-based searches miss most of the glueball jet signal. To understand why, the rest of this section describes the features of the glueball jets that these searches rely on.

\begin{figure}[htpb]
  \centering
  \includegraphics[width=0.495\textwidth]{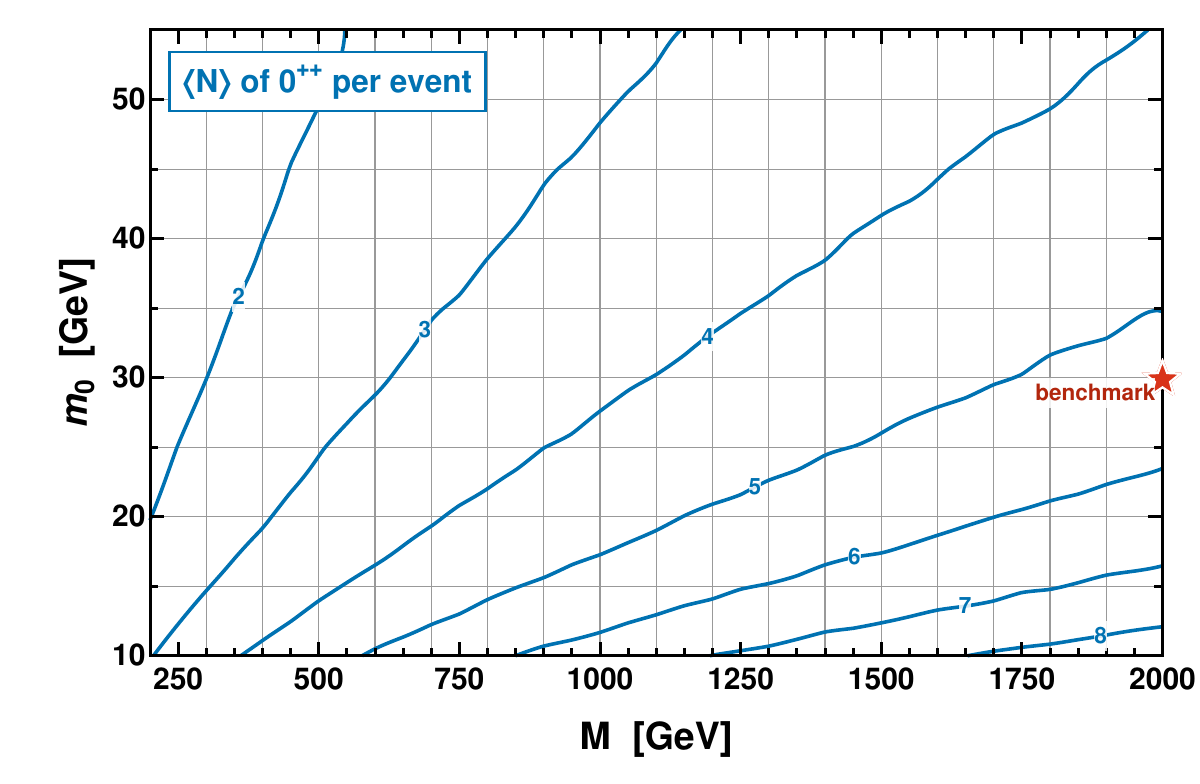}\hfill
  \includegraphics[width=0.495\textwidth]{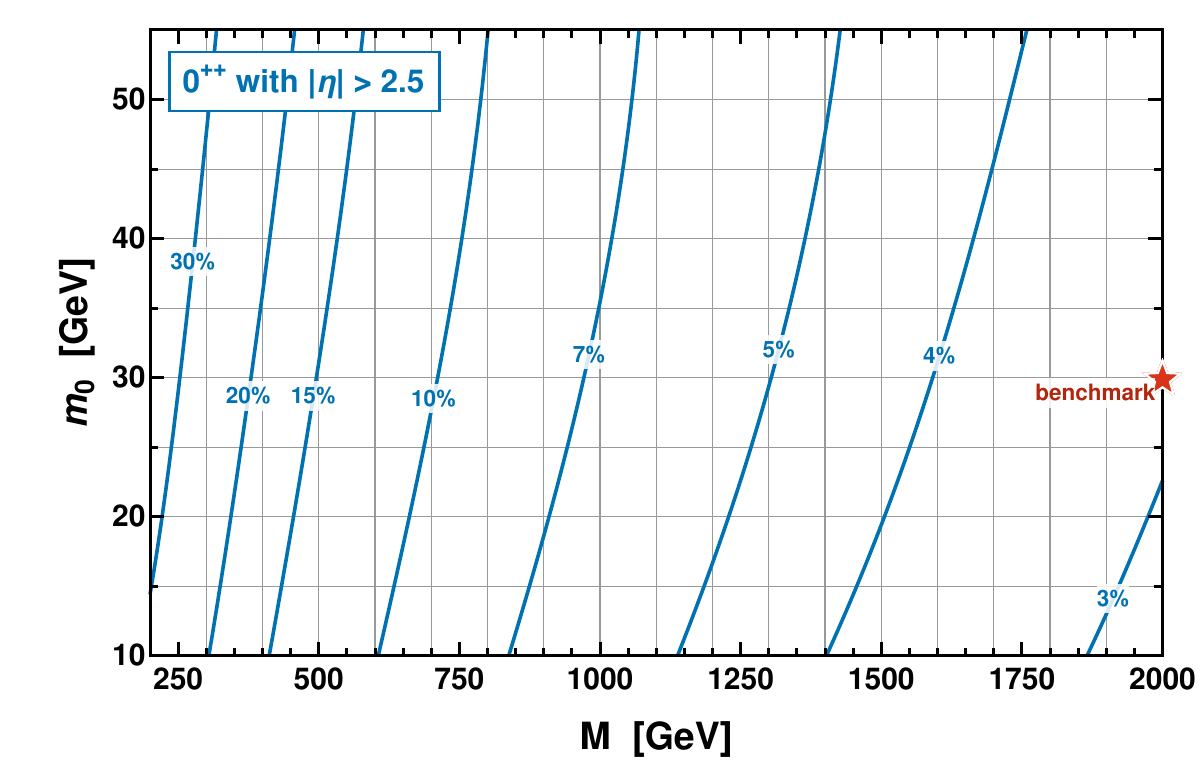}
  \caption[Glueball multiplicity and forward fraction]{\label{fig:glueballs}
  Left: mean number of $\zpp$ glueballs per event. Right: fraction of $\zpp$ glueballs with $|\eta|>2.5$, from a smooth fit to the simulated values. Both are shown as functions of $M$ and $m_0$ for events without ISR, and neither depends on $c_g$. The star marks the benchmark point.}
\end{figure}

All glueballs produced in an event come from one $\Psi_0$, so the whole hidden shower is boosted with the laboratory-frame velocity of $\Psi_0$ derived in \cref{sec:quirks}. A typical event contains several $\zpp$
glueballs. Figure~\ref{fig:glueballs} (left) shows that their number grows with $M$ and falls with $m_0$. At the benchmark point of $M=2000\GeV$, $m_0=30\GeV$, and $c_g=1/16$, an
average of $4.9$ decays per event fall inside the inner-detector fiducial volume (FV).
%This multiplicity matters for the vertex selections discussed in \cref{sec:svej-search}. 
At low $M$, the longitudinal
boost of $\Psi_0$ sends many glueballs forward, outside the tracker (\cref{fig:glueballs}, right).

In \cref{sec:glueballs} we saw that $\zpp$ glueballs decay with the branching fractions of a SM-like Higgs boson of mass $m_0$. 
%We take these from HDECAY~\cite{Djouadi:1997yw,Djouadi:2018xqq} and keep the $b\bar b$, $c\bar c$, $gg$, and $\tau^+\tau^-$ channels.\footnote{ The remaining $s\bar s,\mu^+\mu^-,\gamma\gamma,WW,$ and $ZZ$ channels sum to well under $0.1\%$ at every $m_0$ considered. We drop them and renormalize the other four.}
Consequently, the glueballs primarily decay to $b\bar b$. For instance, this channel  accounts for more than $80\%$ of decays for $m_0\ge15\GeV$, though at
$m_0=10\GeV$, close to the $b\bar b$ threshold, it falls to $36\%$. For these light glueballs $c\bar c$ and
$\tau^+\tau^-$ contribute $23\%$ of the width each and $gg$ $18\%$. 

In our simulation, we treat all these as isotropic two-body decays in the glueball rest frame. That is, each daughter of mass $m_f$ has momentum
\begin{equation}
  |\vec p\,| = \frac{m_0}{2}\sqrt{1-\frac{4m_f^2}{m_0^2}}~,
  \label{eq:two-body-decay}
\end{equation}
which must be boosted to the laboratory frame. We replace the daughters with hadrons and charged tracks by simulating every decay within the outer edge of the hadronic calorimeter with Pythia~8~\cite{Bierlich:2022pfr}. Pythia showers and hadronizes the daughters and decays each unstable
hadron and $\tau$ lepton, including the $B$ and $D$ hadrons, at its own displaced
vertex. 

Before proceeding, we define the charged tracks, jets, $H_T$, and $\MET$ used in our work. Tracks are charged hadrons with $p_T>1\GeV$ and $|\eta|<2.5$ produced inside the tracking volume, which we take to be $\rho<300$~mm and $|z|<500$~mm. This is the definition of~\cite{Carrasco:2025bct}, which lets us validate our implementation of their selection against the published cutflow in \cref{sec:validation}. We assume 100\% tracking efficiency and smear the transverse and longitudinal
impact parameters, $d_0$ and $z_0$, with resolutions
$\sigma_{d_0}=\sqrt{(0.03~\text{mm})^2+(0.01~\text{mm}\GeV/p_T)^2}$ and
$\sigma_{z_0}=0.1$~mm. 

Jets are clustered from all final-state particles except
neutrinos and muons. We use the anti-$k_T$ algorithm~\cite{Cacciari:2008gp} of radius
$R=0.4$, unless otherwise specified. Unless otherwise specified, each jet must also have $p_T>20\GeV$. We define $H_T$ to be the scalar sum of the jets' transverse momenta. The $\MET$ is the magnitude of the vector sum of the transverse momenta of all visible final-state particles. Without initial-state radiation, $\Psi_0$ carries no transverse momentum, so $\MET$ vanishes when no glueball decays before leaving the hadronic calorimeter (HCal).

We emphasize that glueball decays contribute to tracks, jets, and $H_T$ only if they occur before
the outer edge of the HCal. Decays in or beyond the muon spectrometer (MS) deposit no calorimeter energy and so cannot be part of a jet. The momentum of a $\zpp$
that decays beyond the HCal (including the endcap) is simply missing. This matters chiefly for the MS searches discussed in
\crefrange{sec:ms2dv-search}{sec:ms1dv-search}, whose barrel fiducial volume begins at
$L_{xy}=3$~m, inside the HCal. Glueballs that decay
between $3$ and $4.25$~m can therefore both deposit calorimeter energy and form an MS vertex. How the two searches treat such decays in their vertex isolation is described with each.

At leading order, $\Psi_0$ has no transverse momentum, and its decay produces two back-to-back hidden gluons. However, initial-state radiation (ISR) can give events some transverse recoil and make them easier to detect. To simulate ISR, we generate squirk pairs with up to one
additional parton in MadGraph and match them to the Pythia~8 shower with the MLM
procedure~\cite{Mangano:2006rw,Alwall:2007fs}. A pair of right-handed selectrons of
the squirk mass serves as a color-singlet stand-in. For the SU(2)-singlet
squirks we consider, both the photon and $Z$ couplings are proportional to the electric
charge. Therefore, the selectron matrix element, including $\gamma$--$Z$ interference, is made equal to that of a squirk pair by a simple multiplicative factor. 

\begin{figure}[htpb]
  \centering
  \includegraphics[width=0.7\textwidth]{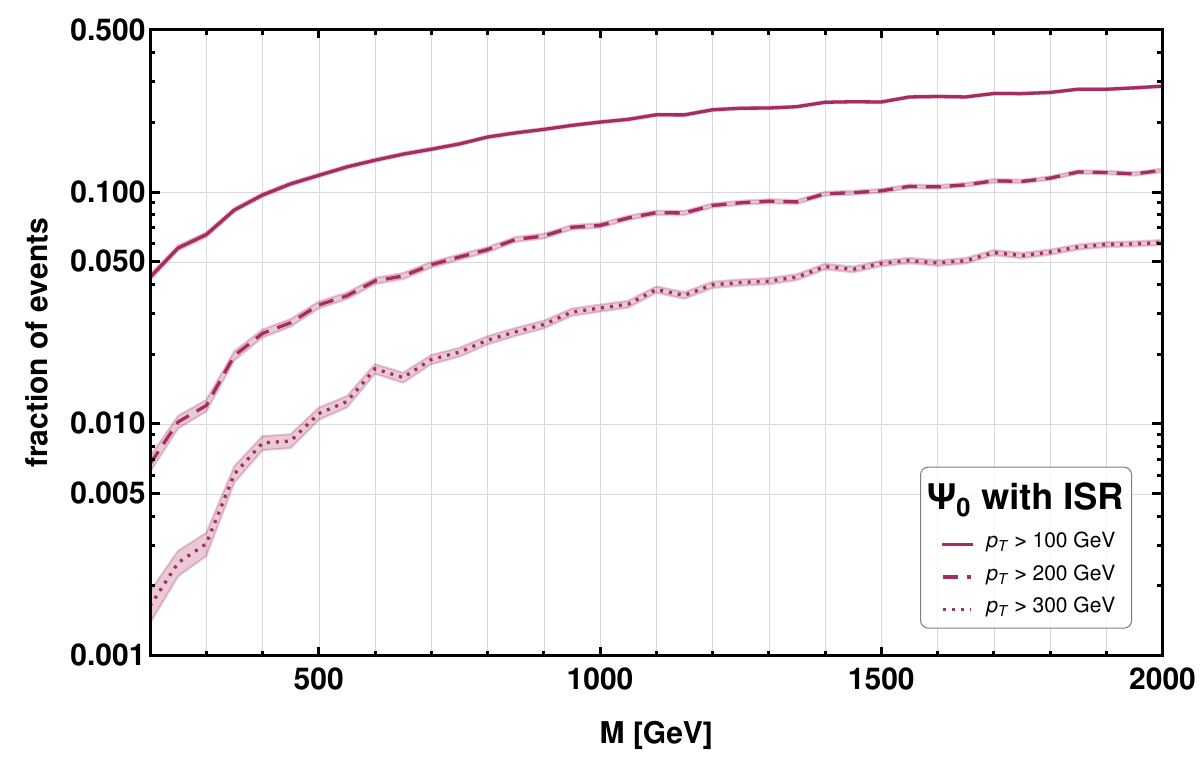}
  \caption[Transverse momentum of $\Psi_0$ with ISR]{\label{fig:psi0_pt}
  Fraction of events in which $\Psi_0$ has $p_T$ above $100$, $200$, and $300\GeV$ with ISR, as a function of $M$. The bands show the statistical uncertainty. Without ISR the bound state has no transverse momentum. The fraction does not depend on $m_0$ or $c_g$.}
\end{figure}

We give the hidden-gluon shower of each event the transverse recoil of a matched event with the same squirk-pair mass. \Cref{fig:psi0_pt} shows that the bound state rarely has a large transverse momentum, although the fraction that does grows with $M$. Selections that use $\MET$ or a recoiling jet are affected most, so we include ISR for the monojet and missing-energy searches of \cref{sec:monojet-bounds,sec:dvmet-search} and for the discovery reach of the SVEJ selection in \cref{sec:svej-reach}. Unless stated otherwise, the other results below, including the cutflows, the trigger comparison, and the validation against the SVEJ benchmark, use events without ISR.

%%%%%%%%%%%%%%%%%%%%%%%%%%%%%%%%%%%%%%%%%%%%%%%%%%%%%%%%%%%%%%%%%%%%%%%%%
\section{Bounds from Existing Searches}
\label{sec:existing-searches}

Before considering the displaced signals of hidden-sector glueballs in \cref{sec:llp-searches}, we discuss constraints from prompt signals. These could bound $\Psi_0$ through visible decay channels or missing energy. Resonance searches probe its rare decays into SM gauge bosons, and monojet searches probe an unseen $\Psi_0$ recoiling against an ISR jet.

%%%%%%%%%%%%%%%%%%%%%%%%%%%%%%%%%%%%%%%%%%%%%%%%%%%%%%%%%%%%%%%%%%%%%%%%%
\subsection{Visible Resonance Searches}
\label{sec:resonance-bounds}

Squirks are unlikely to annihilate before they reach the ground
state~\cite{Kang:2008ea,Evans:2018jmd}, so the visible signals of $\Psi_0$ come from decays
of the $s$-wave ground state into the gauge-boson pairs $\gamma\gamma$, $Z\gamma$,
$ZZ$, and, for $\Psi_{0,L}$, $W^+W^-$ (\cref{fig:BRs_Psi0}). Decays involving the
Higgs~\cite{Barela:2023exp} are neglected because the squirks are assumed to have negligible coupling to it.

%A small branching ratio alone does not put a state beyond the reach of resonance searches.
%: the Higgs boson was discovered in the diphoton channel with $\BR(h\to\gamma\gamma)\approx2\times10^{-3}$, because its gluon-fusion production cross section is large. 
%What a resonance search constrains is the product $\sigma\times\BR$. For $\Psi_0$, a diphoton branching ratio below $1\%$ multiplies a purely electroweak Drell--Yan production cross section.

The diphoton channel is the cleanest and most powerful. We compare $\sigma(pp\to\Psi_0)\times\BR(\Psi_0\to\gamma\gamma)$, using the cross section of \cref{sec:neutral-motivation}, with the ATLAS resonance search~\cite{ATLAS:2021uiz}. To estimate the sensitivity of the high-luminosity run, which has nearly the same
collision energy, we scale the current cross-section limit by
\begin{equation}
\sigma_\text{HL}=\sigma_0\sqrt{\frac{\Lum_0}{\Lum_\text{HL}}}~,
\end{equation}
where $\Lum_0$ and $\Lum_\text{HL}$ are the luminosities of the current search and of
the high-luminosity run. Figure~\ref{fig:bounds_aa_proj} shows the rates of both bound states, together with the observed limit and the limit projected to
$\Lum_\text{HL}=3000\ifb$. Neither rate reaches the observed limit. For $\Psi_{0,R}$ the rate lies below even the projected limit over the whole mass range, so the LHC is unlikely to discover it in this channel.\footnote{The two are closest at $M=200\GeV$, where the projected limit is about $1.8$ times the rate for $m_0=20\GeV$. The ATLAS limits apply only to photons with $|\eta|<2.37$, where the leading photon has $E_T>0.30\,m_{\gamma\gamma}$ and the subleading photon $E_T>0.25\,m_{\gamma\gamma}$. Applying these cuts widens the margin to about three.}

Reference~\cite{Forsyth:2025wks} excluded $M\lesssim200\GeV$ for $\Psi_{0,L}$,
assuming a diphoton branching ratio of $1\%$. With the branching ratio computed from the widths of \cref{app:widths},
$0.3$--$0.6\%$, its rate lies at least a factor of $1.8$ below the observed limit. Because $\Psi_{0,L}$ is produced four to five times more often than $\Psi_{0,R}$, its rate exceeds the projected limit up to $M\approx410\GeV$ for $m_0=20\GeV$ and $330\GeV$ for $m_0=50\GeV$. The fiducial cuts lower these masses by about $100\GeV$. The HL-LHC could therefore probe $\Psi_{0,L}$ at low mass. Neither bound state is
excluded by current diphoton searches, and the lower edge of the mass range we consider comes from
the LEP exclusion of electrically charged states below roughly
$100\GeV$~\cite{Egana-Ugrinovic:2018roi}, which requires $M\gtrsim200\GeV$ for a pair of
squirks.

\begin{figure}[htpb]
  \centering
  \includegraphics[width=0.7\textwidth]{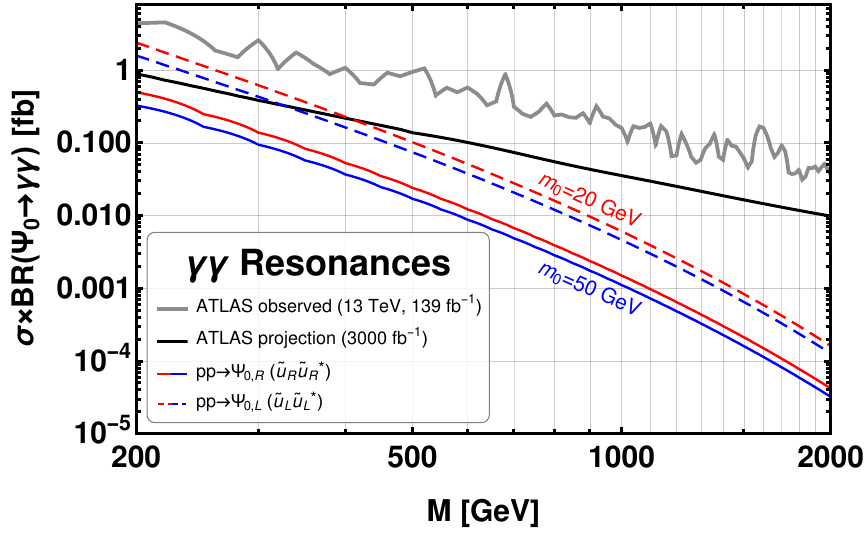}
  \caption[Diphoton bounds on $\Psi_0$]{Rate for
  $pp\to\Psi_0\to\gamma\gamma$ for right-handed (solid) and left-handed (dashed) bound states and two glueball masses, compared with the observed limit of
  the ATLAS diphoton resonance search~\cite{ATLAS:2021uiz} and its expected limit projected to
  $3000\ifb$. The rates are not reduced by the fiducial acceptance of the search, $0.6$--$0.8$ depending on $M$.}
  \label{fig:bounds_aa_proj}
\end{figure}

The other visible channels are less sensitive. For $\Psi_{0,R}$ the $Z\gamma$ and
$ZZ$ branching ratios are at most $0.60$ and $0.09$ times the diphoton one (\cref{e.width_pp,e.width_zp,e.width_zz}). Over the mass ranges they cover, the ATLAS limits on $Z\gamma$~\cite{ATLAS:2023wqy} and
$ZZ$~\cite{ATLAS:2020tlo} resonances exceed the corresponding rates by factors of more
than $100$ and $1000$, respectively. The $\Psi_{0,R}$ state does
not couple to the $W$, while $\Psi_{0,L}$ decays to $W^+W^-$ with a branching ratio of at most
about $10\%$. Even if it were $100\%$ the rate would lie below the experimental limits~\cite{ATLAS:2020fry,CMS:2021klu} on $WW$
resonances~\cite{Forsyth:2025wks}.

%%%%%%%%%%%%%%%%%%%%%%%%%%%%%%%%%%%%%%%%%%%%%%%%%%%%%%%%%%%%%%%%%%%%%%%%%
\subsection{Monojet, Missing-Energy, and Semi-Visible-Jet Searches}
\label{sec:monojet-bounds}

An initial-state jet recoiling against a $\Psi_0$ whose glueballs all escape the
detector produces a monojet
signature. 
%The glueballs that decay inside the detector make these events less monojet-like, since their decay products add jets and balance part of the recoil. 
We apply the ATLAS monojet search~\cite{ATLAS:2021kxv} to the ISR events described in \cref{sec:svej-signature}. The search requires a leading jet with $p_T>150\GeV$ and $|\eta|<2.4$, and at
most four jets with $p_T>30\GeV$. Each jet must be separated in azimuth from the missing transverse momentum. Note that this means the search can be applied when some glueballs do decay within the detector, though each reduces the $\MET$.

The strategy also forbids isolated electrons or muons, and requires $\MET$ above thresholds from $200$ to $1200\GeV$. Figure~\ref{fig:monojet} shows the expected yield in the most sensitive of these regions, divided by the number of events the search excludes there. The signal reaches at most about $2\%$ of the limit. The two glueball masses give nearly the same ratio, because the most sensitive couplings make the glueballs long-lived enough to escape the detector. Even if the limit improved with the square root of the luminosity, $3000\ifb$ would bring the signal only to about a tenth of it. Consequently, monojet searches are not sensitive to these types of natural quirk bound states, even with the full HL-LHC dataset.

\begin{figure}[htpb]
  \centering
  \includegraphics[width=0.7\textwidth]{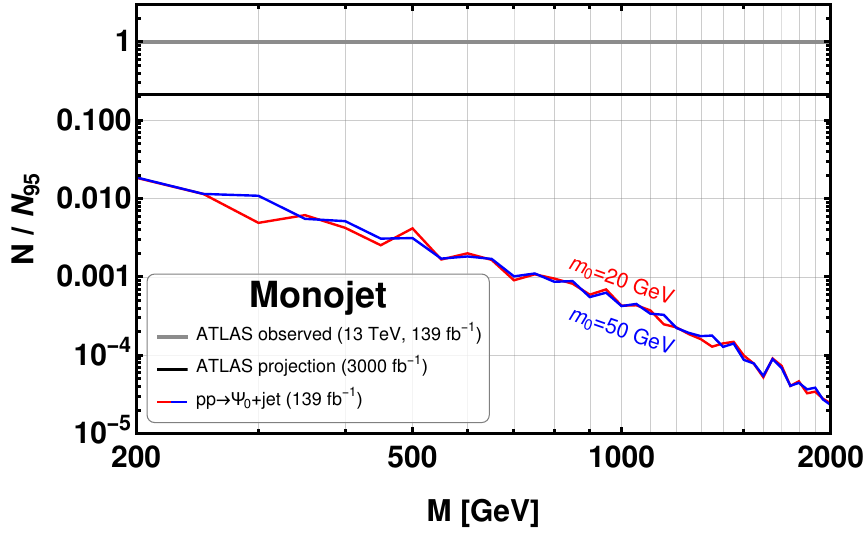}
  \caption[Monojet yield relative to the ATLAS limit]{\label{fig:monojet}
  Expected yield of events with ISR in the most sensitive $\MET$ region of the ATLAS monojet search~\cite{ATLAS:2021kxv}, divided by the number of events the search excludes there, for two glueball masses and the largest ratio over $c_g\le1/16$. The black line marks where the ratio would reach the limit if the limit improved with the square root of the luminosity up to $3000\ifb$.}
\end{figure}

Searches for semi-visible jets~\cite{CMS:2021dzg,ATLAS:2025kuz,ATLAS:2023swa,CMS:2026jur} target dark showers in which some dark hadrons decay promptly to quarks and the rest escape. Our signal resembles them when the glueballs decay within a few millimeters. These searches are designed for TeV-scale mediators. The resonant searches require the transverse mass of the two leading jets and $\MET$ to exceed $1.5\TeV$~\cite{CMS:2021dzg,ATLAS:2025kuz}. The nonresonant searches require $\MET>600\GeV$ and $H_T>600\GeV$~\cite{ATLAS:2023swa}, or $H_T+\MET>1.3\TeV$~\cite{CMS:2026jur}. For a $\Psi_0$ produced at rest, neither the transverse mass nor $H_T+\MET$ can exceed $M$, so only $M\gtrsim1.2\TeV$ can pass. At these masses, fewer than about ten bound states are produced in the Run 2 data, before any selection. With ISR, at most about $15$ events have $\MET>600\GeV$, against a background of about $17\,000$ events in the signal region of~\cite{ATLAS:2023swa}. These searches therefore cannot constrain our signal.

%%%%%%%%%%%%%%%%%%%%%%%%%%%%%%%%%%%%%%%%%%%%%%%%%%%%%%%%%%%%%%%%%%%%%%%%%
\section{Existing Long-Lived-Particle Searches}
\label{sec:llp-searches}
\label{sec:recast-searches}
\label{sec:param-grid}

Long-lived particle searches are close in spirit to our signal. We consider three:
the ATLAS CalRatio search~\cite{ATLAS:2022zhj} and two ATLAS searches for DVs in the muon
spectrometer~\cite{ATLAS:2022gbw,ATLAS:2025pak}. CMS has similar searches in the tracker~\cite{CMS:2018tuo,CMS:2021tkn,CMS:2024xzb} and muon detectors~\cite{CMS:2021juv,CMS:2024bvl}, whose reach for hidden-valley showers is studied in~\cite{Liu:2025bbc}. At $M\approx200\GeV$, the limits that the CMS displaced-jet search~\cite{CMS:2024xzb} sets on Higgs decays to long-lived scalars are comparable to the $\Psi_0$ production cross section. That search requires two displaced jets, and our events have fewer and softer displaced $b$-quark jets than the Higgs decays it targets. We estimate that our yield stays about five times below its limit. Searches that require large $\MET$ need ISR for our signal, and we consider them in \cref{sec:dvmet-search}.

In the rest of this section we focus on the ATLAS searches and use the ATLAS detector geometry, but expect similar results for CMS. 
%For each event we have the set of $\zpp$ decays, with their positions and decay channels, the hadrons and tracks they produce, and the event quantities of \cref{sec:svej-signature}. From these we evaluate the acceptance of each search. 
Every search requirement that can be evaluated without detector simulation is applied as each search defines it. However, 
vertex-reconstruction efficiencies, per-jet discriminants, and event-level boosted-decision-tree (BDT) scores are not modeled. 
%Hence, the acceptances follow from the detector geometry, the decay kinematics, and the hadronization of the decay products. 
In place of a full cutflow, we report how acceptance is reduced by each successive geometric and kinematic requirement. 
%This shows which requirements remove the most signal.

We consider a grid of $37\times10\times14$ points in
bound-state mass $M\in[200,2000]\GeV$ (in $50\GeV$ steps), glueball mass
$m_0\in\{10,15,\dots,55\}\GeV$, and Higgs-portal coupling $c_g = 2^{-n}$ for $n=0,\dots,13$. In folded SUSY the rough upper bound is $c_g=1/16$, so our physically motivated region is $n\ge4$. 
%Larger couplings map onto shorter decay lengths. The reach projections in \cref{sec:svej-reach} are shown only for $c_g\le1/16$. 
At each grid point we simulate squirk production with MadGraph and the hidden-gluon shower with HiddenGlue and Pythia~8.3. Bound-state de-excitation and decays are applied according to the results in \cref{sec:signal-model}, and the decay products are hadronized as described in \cref{sec:svej-signature}.

%%%%%%%%%%%%%%%%%%%%%%%%%%%%%%%%%%%%%%%%%%%%%%%%%%%%%%%%%%%%%%%%%%%%%%%%%
\subsection{CalRatio}
\label{sec:calratio-search}

The CalRatio search~\cite{ATLAS:2022zhj} targets pairs of long-lived neutral particles decaying hadronically inside the ATLAS HCal. It classifies them as calorimeter-ratio (CalRatio) jets if they are narrow, have a high ratio of HCal energy to electromagnetic calorimeter energy, and have no associated tracks. Two $\zpp$ decays in the HCal, with no additional prompt activity, produce this signature. In our simulation, a glueball decay is a CalRatio jet candidate if it decays within HCal, barrel or endcap, has $|\eta|<2.5$, and its transverse energy exceeds $80\GeV$. The jet transverse energy is $E_T=\sum_i E_i\sin\theta_i$,
summed over all final-state particles of the decay other than neutrinos and muons. 

Each jet must also lie outside $1.45\le|\eta|\le1.55$ and arrive within $-3<t<15$~ns. An event is accepted if at least two CalRatio jets are found and all jets in the event,
those with $p_T>40\GeV$ and $|\eta|<2.5$, satisfy $H_T^\text{miss}/H_T<0.6$, where $H_T$ is the scalar and $H_T^\text{miss}$ the vector sum of their transverse momenta. We do not apply the requirement that no track with $p_T>2\GeV$ lie within $\Delta R<0.2$ of a CalRatio jet. Counting only tracks consistent with the primary vertex, which standard tracking reconstructs, it would lower the acceptance by at most $2\%$. Even counting the displaced tracks of other glueball decays, it would lower it by up to $16\%$, which does not change the conclusions of \cref{sec:atlas-results}.

%%%%%%%%%%%%%%%%%%%%%%%%%%%%%%%%%%%%%%%%%%%%%%%%%%%%%%%%%%%%%%%%%%%%%%%%%
\subsection{Muon-Spectrometer Two-Vertex Search}
\label{sec:ms2dv-search}

The MS 2-DV search~\cite{ATLAS:2022gbw} requires two displaced vertices reconstructed in the muon spectrometer. A vertex is accepted in the barrel for $|\eta|<0.7$ and $3<L_{xy}<8$~m, or in the endcaps for $1.3<|\eta|<2.5$, $5<|L_z|<15$~m, and $L_{xy}<10$~m. Each vertex must be isolated from jets with $p_T>30\GeV$, by $\Delta R>0.3$ in the barrel and $\Delta R>0.6$ in the endcaps. Jets whose energy is almost entirely
hadronic, $\log_{10}(E_\text{HAD}/E_\text{EM})>0.5$, are not used, so that a long-lived particle decaying near the outer edge of the HCal does not veto its own MS vertex. We implement this by building the jets used for the isolation requirement only from the hadrons of glueballs that decay in front of the HCal.
An event passes if it contains at least two isolated vertices, in any combination of barrel and endcap,
separated by $\Delta R>1$. 
%Requiring two such vertices in the same event is a severe cut, and the right panel of \cref{fig:cutflows} shows that it removes more events than any other stage of the selection.

To apply this to our scenario, in each event we count the glueball decays in the MS volumes and require at least two isolated vertices. Because each event contains several $\zpp$ glueballs, $1.6$\textendash$5.3$ on average depending on $M$, the two-vertex acceptance is not the square of the
single-vertex acceptance. 
%The square overestimates the two-vertex rate by a factor of about $1.6$. 
We do not fold in the per-vertex trigger and reconstruction efficiencies of~\cite{ATLAS:2022gbw}, so acceptance overestimates the efficiency of the full search. We estimate this effect in \cref{sec:atlas-results}.

%%%%%%%%%%%%%%%%%%%%%%%%%%%%%%%%%%%%%%%%%%%%%%%%%%%%%%%%%%%%%%%%%%%%%%%%%
\subsection{Muon-Spectrometer One-Vertex Search}
\label{sec:ms1dv-search}

The MS 1-DV search~\cite{ATLAS:2025pak} relaxes the two-vertex requirement of \cref{sec:ms2dv-search} to a single MS vertex in the same fiducial volume. In the channel we use,
the event must also have $\MET>20\GeV$ and $H_T^\text{miss}>40\GeV$, where $H_T^\text{miss}$ is the
magnitude of the vector sum of jets with $p_T>20\GeV$. The vertex must be isolated from
all jets with $p_T>20\GeV$ by $\Delta R>0.8$, including jets from glueballs that decay inside the HCal, and an event passes if any of its MS vertices is isolated.

%%%%%%%%%%%%%%%%%%%%%%%%%%%%%%%%%%%%%%%%%%%%%%%%%%%%%%%%%%%%%%%%%%%%%%%%%
\subsection{Calorimeter and Muon-Spectrometer Acceptance}
\label{sec:atlas-results}

\begin{figure}[tpb]
  \centering
  \includegraphics[width=0.495\textwidth]{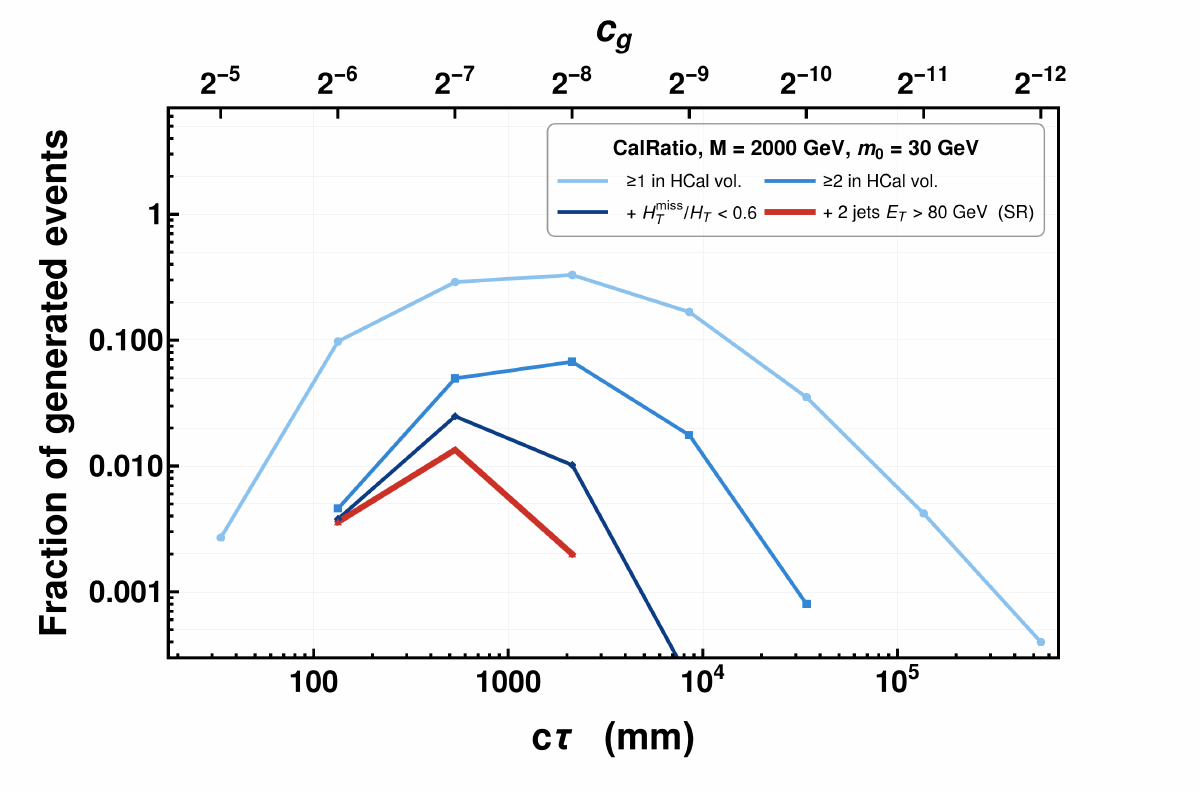}\hfill
  \includegraphics[width=0.495\textwidth]{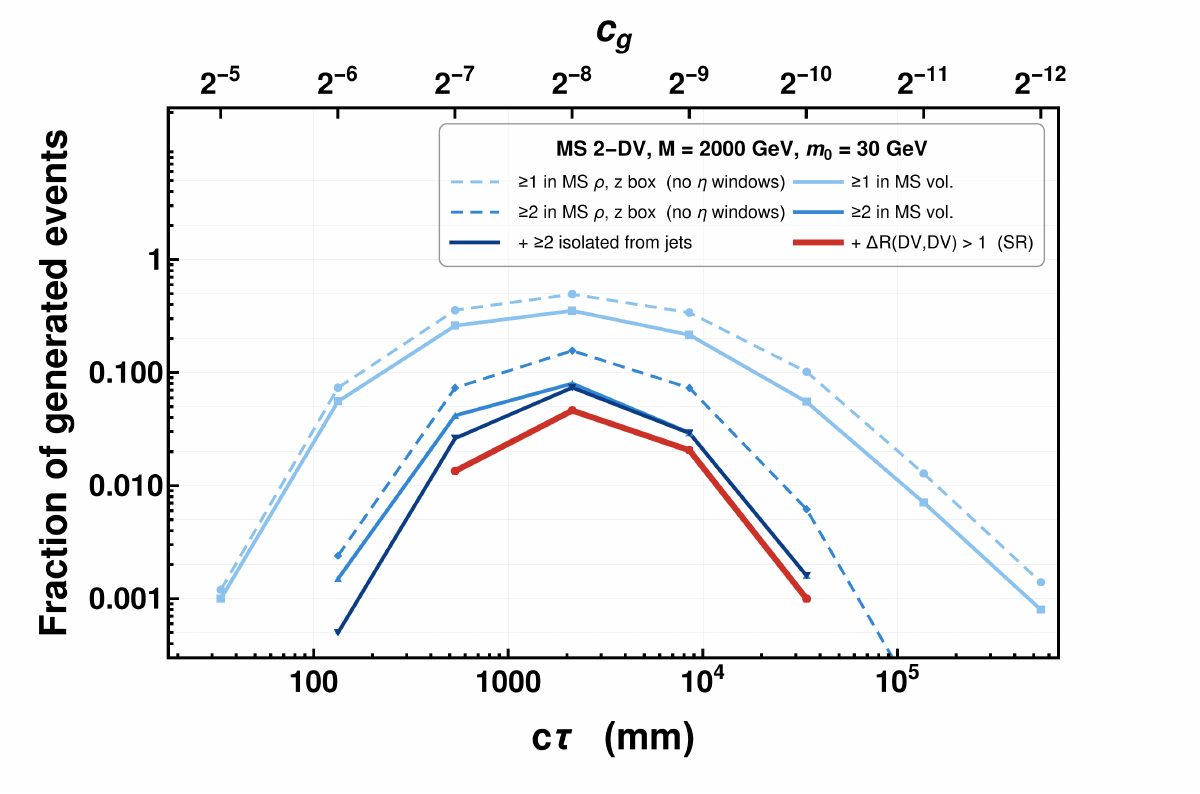}
  \caption[Acceptance breakdown for the ATLAS searches.]{\label{fig:cutflows}
  Fraction of generated events that survive each successive requirement of the
  CalRatio search~\cite{ATLAS:2022zhj} (left) and the MS 2-DV
  search~\cite{ATLAS:2022gbw} (right), as a function of the $\zpp$ proper decay length
  $c\tau$, at $M=2000\GeV$ and $m_0=30\GeV$. The requirements are applied in the order
  listed. 
  %Left: at least one and at least two decays in the HCal, the $H_T^\text{miss}/H_T$ requirement, and two candidates with $E_T>80\GeV$ (\cref{sec:calratio-search}). Right: at least one and at least two decays in the MS volume, at least two isolated vertices, and $\Delta R>1$ between two of them(\cref{sec:ms2dv-search}). 
  The dashed curves count decays anywhere within the MS radial and longitudinal limits, before the $\eta$ windows are applied.}
\end{figure}
%%%%%%%%%%%%%%%%%%%%%%%%

Figure~\ref{fig:cutflows} shows the fraction of events that pass the CalRatio (left) and MS 2-DV (right) searches at
$M=2000\GeV$ and $m_0=30\GeV$. Acceptance is largest for meter-scale decay lengths, and the dominant loss comes from demanding a 
second vertex.

%Dividing each stage by the one before it shows where the events are lost. The second-vertex requirement is the only stage that removes most of the remaining events for both searches at every decay length. It never keeps more than about a quarter of them.
The other requirements depend on $c\tau$ in opposite ways. The CalRatio
$H_T^\text{miss}/H_T$ and $E_T>80\GeV$ cuts keep most events at
$c\tau\approx0.1$~m but only a fifth or less at $c\tau\approx2$~m. The efficiency of the MS jet-isolation requirement rises
from about $0.3$ to near unity as decay length increases. 
%The $\Delta R>1$ separation of the two MS vertices keeps about two thirds of the events at the peak. 
The improvement of jet-isolation efficiency with $c\tau$ has a simple origin. At shorter decay lengths more glueballs decay before the calorimeter and produce ordinary jets, which can fall inside the isolation cone around an MS vertex. As the decay length increases fewer such jets are produced and the isolation requirement removes almost no events.

Across the full parameter space, acceptances remain small. Those of CalRatio and the MS 2-DV search peak at about $0.015$ and $0.06$ for $c_g\le1/16$. The MS 1-DV search's largest loss comes from jet isolation, which removes about $60\%$ of the remaining events at its peak, where its acceptance reaches $0.08$. This small acceptance is not surprising. These searches were designed for different signals, not high-multiplicity hidden showers. %of $\zpp$ glueballs, and they lie in detector regions that our glueballs reach only for the smallest couplings.

Of course, acceptance is only part of search sensitivity. Squirk production is largest at low $M$, where SVEJ selection keeps only the rare events with a hard ISR (\cref{sec:svej-reach}). For similar masses the MS 2-DV acceptance corresponds to about $110$ events in $139\ifb$. The search~\cite{ATLAS:2022gbw} observed no events with an expected background of $0.32\pm0.05$, so it excludes about three signal events at the $95\%$ confidence level. Acceptance alone would therefore exclude our signal. However, the trigger and vertex-reconstruction efficiencies must also be included, and for our signal these are small.

The above search~\cite{ATLAS:2022gbw} provides both these efficiencies for a single vertex, as functions of the velocity and decay position of the LLP, for each benchmark model. As an estimate, we apply them to each isolated vertex in our events, taking the~\cite{ATLAS:2022gbw} benchmark that is closest to ours in LLP mass. First, we apply our methods to the search benchmarks. For each benchmark, our method overestimates the published total signal efficiency by a factor of $1.1$ to $1.8$. 

Applied to our signal, these efficiencies lower the yield about five times more than for the benchmarks, because they rise steeply with velocity. In a shower of many particles the glueballs that reach the MS are slower (with median $\beta=0.85$--$0.93$) than the benchmark two-body decays, with $\beta\approx0.96$--$0.99$. With the efficiencies of the benchmark nearest to ours in LLP mass, we expect fewer than one event in $139\ifb$ at $M=200\GeV$, and no point of our grid is excluded.
Of the three searches, the MS 2-DV search comes closest to sensitivity, for $M\lesssim300\GeV$ and decay lengths of $1$--$10$~m. With $3000\ifb$, and its background scaled with luminosity to about $7$ events, we estimate about $18$, $8$, and $3$ events at $M=200$, $300$, and $500\GeV$, respectively. This reaches $5\sigma$ only near $M=200\GeV$.

The other two searches are not sensitive to our scenario. The MS 1-DV search retains fewer than one signal event in $139\ifb$, while~\cite{ATLAS:2025pak} excludes about $15$ and $52$ signal events in its endcap and barrel channels. ISR raises its acceptance at $M=200\GeV$ by a factor of about $17$, but with the efficiencies included the yield stays below $15\%$ of the limit in either channel. High-luminosity runs do not substantially change the outcome. 
%At $3000\ifb$, where its background grows to several thousand events, it gives at most $73$ events against the roughly $900$ needed for $5\sigma$. 
The same is true of the CalRatio search~\cite{ATLAS:2022zhj}. In $3000\ifb$ its acceptance alone gives at most $13$ events, against a scaled background of about $400$. Therefore, none of the three searches bounds the signal. As we find below, the MS 2-DV search and the SVEJ search are complementary. The former has some sensitivity for $M\lesssim300\GeV$ at meter-scale decay lengths, and the latter covers
$M\gtrsim500\GeV$ at decay lengths of millimeters to centimeters (\cref{sec:svej-reach}).
%%%%%%%%%%%%%%%%%%%%%%%%
% Reach panels for the two ATLAS searches, regenerated 2026-11-09 in figs-NeutralQuirks/
% (CalRatio B = {400, 1000}, MS 2-DV B = {7, 100}). The CalRatio panel has no region at any
% m0 (best point 12.9 events in 3000/fb, 40.7 needed for 2 sigma at B = 400). Before
% uncommenting: the 400 of Ref. Carrasco:2025bct is for 550/fb at 14 TeV (about 2200 when
% scaled to 3000/fb). Both panels are acceptance only, without the MS efficiency maps.
% \begin{figure}[htpb]
%   \centering
%   \includegraphics[width=0.495\textwidth]{reach_CalRatio_m0-30.pdf}\hfill
%   \includegraphics[width=0.495\textwidth]{reach_MS2DV_m0-30.pdf}
%   \caption[Discovery reach of the two ATLAS searches.]{\label{fig:reach_ATLAS}
%   Projected reach of the CalRatio search (left) and the MS 2-DV search (right) at
%   $3000\ifb$ and $m_0=30\GeV$, on the same axes as \cref{fig:reach_SVEJ}. The
%   backgrounds are [CalRatio: to be set] and, for MS 2-DV, $B=7$ (the published
%   background scaled to $3000\ifb$) and $B=100$. Both acceptances carry no
%   reconstruction correction, so these contours are upper bounds in the sense of
%   \cref{sec:validation}.}
% \end{figure}

%%%%%%%%%%%%%%%%%%%%%%%%%%%%%%%%%%%%%%%%%%%%%%%%%%%%%%%%%%%%%%%%%%%%%%%%%
\subsection{Displaced Vertices with Missing Energy}
\label{sec:dvmet-search}

Several searches look for DVs in the inner detector together with large
$\MET$. Without ISR the $\MET$ in our events comes only from the imbalance between the visible and invisible glueballs, and none have $\MET>200\GeV$ for $M\le400\GeV$. With ISR the stable glueballs recoil against the visible jet, so that $3\%$ of events at $M=200\GeV$ and $8\%$ at $500\GeV$ have $\MET>200\GeV$, and we can apply these search strategies. These are the ATLAS search for displaced vertices with $\MET$~\cite{ATLAS:2026gcd}, the corresponding CMS search~\cite{CMS:2024trg}, and the CMS search for displaced vertices with low-momentum tracks recoiling against an ISR
jet~\cite{CMS:2025qkk}. As with the searches above, every requirement that can be evaluated from the particles of each event is applied and reconstruction efficiencies are not.
%The yields are therefore upper bounds unless a correction is stated.

The ATLAS search~\cite{ATLAS:2026gcd} uses $137\ifb$ and a vertexing algorithm designed for the displaced decays of heavy-flavor hadrons. Its region with one such vertex (1FDV) is the most sensitive to our signal. It requires $\MET>150\GeV$, and above $180\GeV$ when the missing momentum is computed from calorimeter energy clusters alone. It also requires a vertex with $4<r<300$~mm and $|z|<300$~mm that has at least five tracks with $|d_0|>0.1$~mm and an invariant mass above $10\GeV$. To build these fuzzy displaced vertices (FDVs), ATLAS first fits pairs of displaced tracks to a common point and keeps the pairs that a boosted decision tree (BDT) identifies as likely to come from the same decay. Each such two-track vertex is called a seed. ATLAS then merges two seeds if they lie within a window of $1$ to $5$~mm of each other in each coordinate, with the window growing with radius, and if the summed transverse momentum of their tracks exceeds a threshold that grows with the largest angle between them. In this way the tracks from the decay point and from the $B$- and $D$-hadron decays that follow form one vertex, placed at the mean position of its seeds.

We cannot reproduce the BDT or the track fits, so we build the seeds from the tracks' production points, without using which glueball a track came from. Displaced tracks produced within $0.1$~mm of each other form one seed, which stands in for the seeds of all their pairs. Two tracks from different production points form a seed at their point of closest approach if their trajectories pass within $0.1$~mm of each other. We then merge our seeds with the same windows and momentum threshold as the search, and veto vertices in the beam pipe and the pixel layers. Three events were observed in this region against an expected background of $0.8\pm0.5$, which excludes $6.4$ signal events at the $95\%$ confidence level. Our
yield without the reconstruction efficiency exceeds this at every $M\le750\GeV$ for some $m_0$ and $c_g$, with up to $95$ and $19$ events at $M=200$ and $500\GeV$. Without ISR there are none below $M=400\GeV$.

Acceptance omits the vertex-reconstruction efficiency, which is small for these vertices. We estimate it from a single benchmark of the search, a supersymmetric model in which a heavy, slow $700\GeV$ neutralino decays to a $650\GeV$ neutralino and a $b$-quark pair. The search gives signal efficiencies for this benchmark at three lifetimes. We simulate this benchmark with an ISR jet from the color-singlet stand-in of \cref{sec:svej-signature}, dress the $b$-quark pair with the same Pythia~8 hadronization as our glueball decays, and apply the same vertex selection as to our signal. Without a reconstruction efficiency this overestimates the three published efficiencies by factors of $5$ to $27$. A per-vertex efficiency $\epsilon_v=0.31\,e^{-r/30\,\text{mm}}$, with $r$ the transverse distance of the vertex from the beam line, reproduces all three to within $7\%$. This efficiency also absorbs the steps of the vertexing that we cannot emulate, such as the BDT and the vertex fits. Using this efficiency the yield is largest at $M=200\GeV$, $m_0=40\GeV$, and $c\tau\approx17$~mm, where $19$ events are expected, three times the excluded $6.4$. It falls to $10$ events at $M=300\GeV$ and $4.8$ at $500\GeV$, and it exceeds $6.4$ at points with $M=200$--$350\GeV$, $m_0=25$--$55\GeV$, and $c\tau\approx3$--$110$~mm (\cref{fig:dvmet}). The region with two vertices gives fewer than one event. 

Our efficiency estimate rests on this one benchmark, whose kinematics differ from our scenario. Its $b\bar b$ pair has a continuous mass instead of the fixed glueball mass, and its parent is slow, while our glueballs are boosted. We capture the uncertainty in this efficiency by rescaling by factors of two. If it is two times smaller, the yield still exceeds the limit at nine points with $M=200\GeV$ and four with $M=250\GeV$, all with $m_0=30$--$55\GeV$ and $c\tau\approx4$--$28$~mm. If it is two times larger, points up to $M=600\GeV$ exceed it. Within this estimate the search likely excludes part of the parameter space below $M\approx350\GeV$, but establishing the exclusion requires the reconstruction efficiency for our signal, which only a simulation
of the detector can provide. With $3000\ifb$, and its background scaled with luminosity to $17.5$ events, the same estimate reaches $5\sigma$ for $M$ up to about $1\TeV$ and $2\sigma$ up to about $1.35\TeV$. This assumes that the background grows in proportion to the luminosity, as the signal does, even with the higher pileup at the HL-LHC.

%%%%%%%%%%%%%%%%%%%%%%%%
\begin{figure}[htpb]
  \centering
  \includegraphics[width=0.495\textwidth]{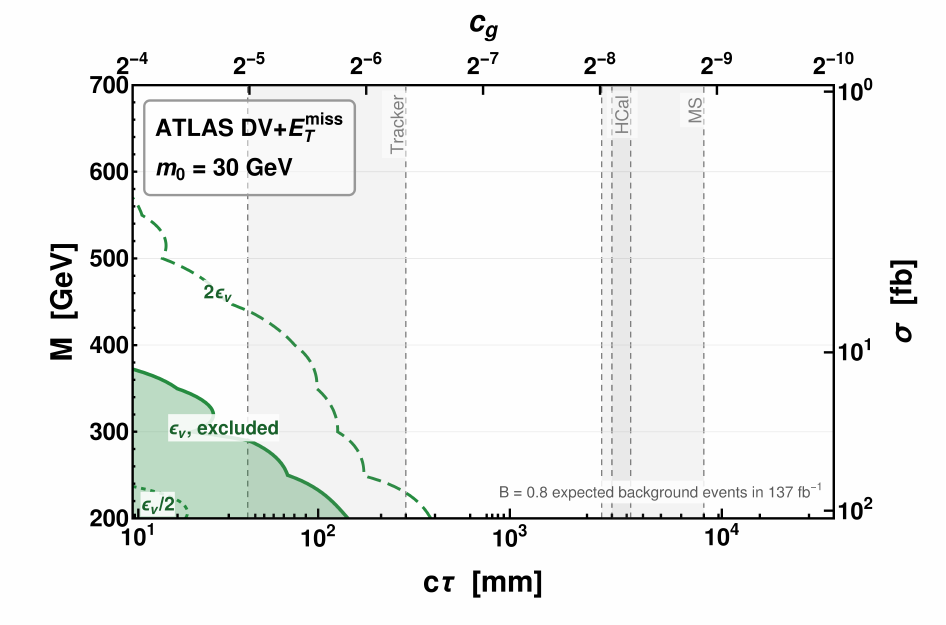}\hfill
  \includegraphics[width=0.495\textwidth]{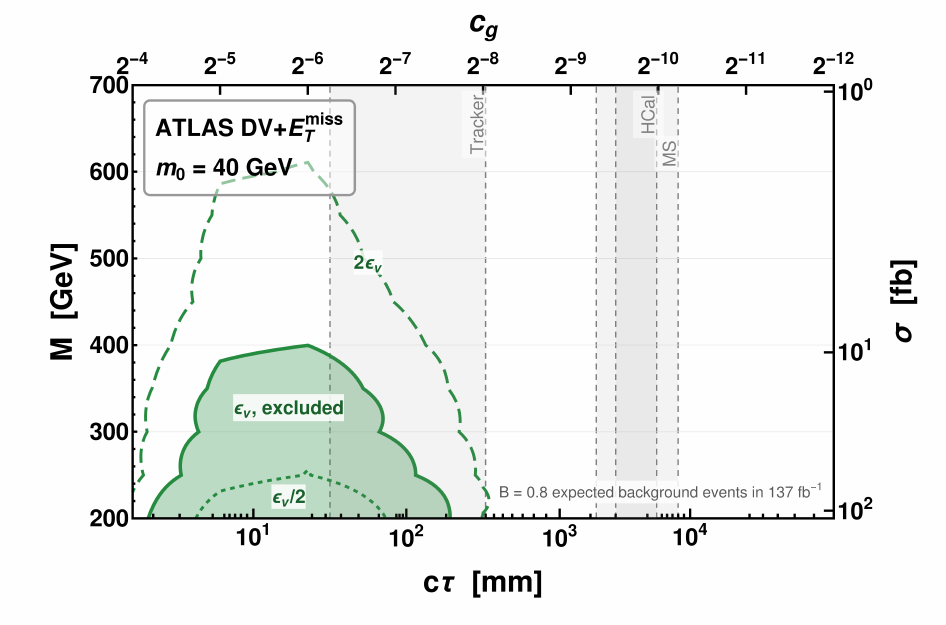}\\[0.5ex]
  \includegraphics[width=0.495\textwidth]{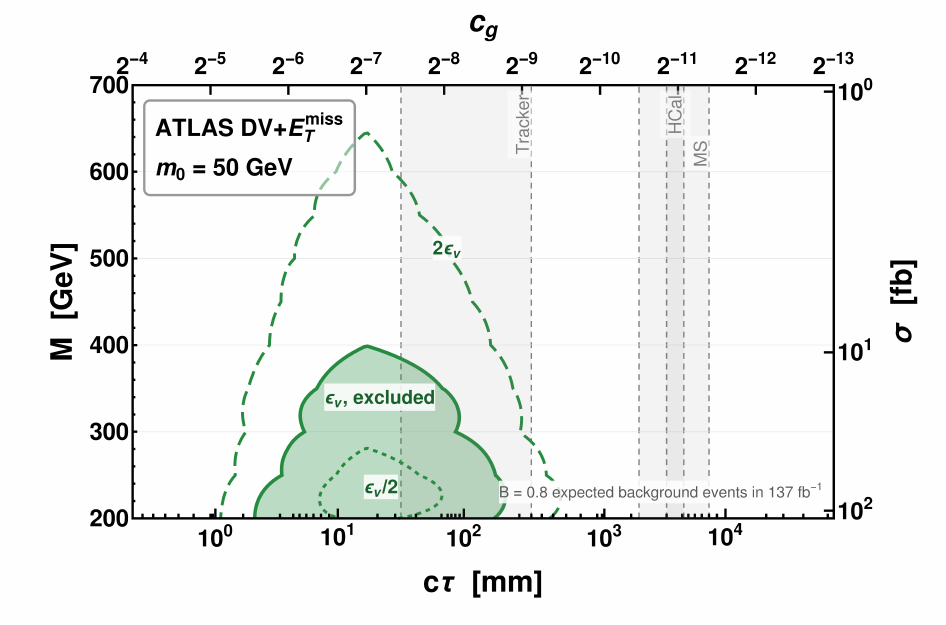}
  \caption[Estimated exclusion by the ATLAS displaced-vertex search with missing energy.]{\label{fig:dvmet}
  Estimated exclusion by the one-vertex region of the ATLAS search for a displaced
  vertex with $\MET$~\cite{ATLAS:2026gcd} with $137\ifb$, for $m_0=30\GeV$ (top left),
  $40\GeV$ (top right), and $50\GeV$ (bottom). Yields include ISR and
  per-vertex reconstruction efficiency $\epsilon_v$ fitted to one benchmark of the
  search. With $0.8$ expected background events, the search excludes $6.4$
  signal events. The shaded region is
  where our yield exceeds $6.4$ with the fitted $\epsilon_v$. The long- and
  short-dashed lines show the same boundary for twice and half of $\epsilon_v$. The axes are
  those of \cref{fig:reach_SVEJ}, with $M$ shown only up to $700\GeV$.}
\end{figure}
%%%%%%%%%%%%%%%%%%%%%%%%

The CMS search~\cite{CMS:2024trg} requires $\MET>200\GeV$ and a vertex inside the beam pipe with at least five tracks whose transverse impact parameter exceeds four times its uncertainty, followed by a machine-learning classifier. Its result excludes about ten signal events in $137\ifb$. With ISR, $487$ of our expected events at $M=200\GeV$ pass the
$\MET$ requirement alone. Requiring five such tracks from production points within $0.1$~mm of each other, as a vertex fit would, leaves $41$, $19$, and $12$ events at $M=200$, $300$, and $400\GeV$. For an exclusion, the classifier and the track and vertex reconstruction would have to keep at least a quarter of these events at $M=200\GeV$, half at $300\GeV$, and nearly all at $400\GeV$. The reconstruction of five displaced tracks alone is likely to cost a factor of two to three. This search could therefore
be at the edge of sensitivity only for $M\approx200$--$300\GeV$.

The $100\ifb$ CMS search for displaced vertices with low-momentum tracks~\cite{CMS:2025qkk} requires $\MET>400\GeV$ and a jet with $p_T>100\GeV$. At $M=200\GeV$ at most $10$ of our events pass its cuts with at least three good tracks, before requirements on track hits and quality that we cannot evaluate. Fewer than one of them has $\MET>700\GeV$, where its backgrounds are smallest, and the rest fall in regions with backgrounds of eight to nine events. 
%This search does not constrain the signal.

Apart from the ATLAS search for a displaced vertex with $\MET$, which we estimate to exclude part of the parameter space below $M\approx350\GeV$, neither the monojet search of \cref{sec:monojet-bounds} nor these searches are sensitive to the glueball showers from natural quirks. We project that at the HL-LHC the ATLAS search could reach the signal up to about $1\TeV$, a much wider mass range than the MS 2-DV search. We return to this signature in \cref{sec:svej-improvements}.

%%%%%%%%%%%%%%%%%%%%%%%%%%%%%%%%%%%%%%%%%%%%%%%%%%%%%%%%%%%%%%%%%%%%%%%%%
\section{The Semi-Visible Emerging Jet Search}
\label{sec:svej-search}

In the previous section we found that existing LLP searches accept little of the hidden shower signal. A selection for semi-visible emerging jets was developed in~\cite{Carrasco:2025bct} using showers of dark pions that decay to light quarks. In this section we adapt it to glueball jets, which differ in three ways that matter for the selection. Most glueballs decay to $b\bar b$, so the tracks of one decay start at several points millimeters apart, and we merge nearby groups of tracks into one vertex, as the ATLAS vertex reconstruction does. Boosted glueballs that decay close to the beam line produce displaced tracks that look prompt, which matters for triggers that count prompt tracks. Finally, more of our shower is invisible, which raises the missing energy of each event and lowers its visible energy. As in \cref{sec:llp-searches}, we impose every requirement that can be evaluated without detector simulation.

We describe the selection and our implementation in \cref{sec:svej-implementation} and compare its trigger with alternatives in \cref{sec:dj-triggers}. In \cref{sec:validation} we validate the implementation against the published cutflow, using events in which every glueball decays to light quarks to separate the effects of $b$-quark decays from those of the shower. We give the discovery reach, including events with ISR at low mass, in \cref{sec:svej-reach}, and discuss in \cref{sec:svej-improvements} how the selection could be modified for quirky bound states.

%%%%%%%%%%%%%%%%%%%%%%%%%%%%%%%%%%%%%%%%%%%%%%%%%%%%%%%%%%%%%%%%%%%%%%%%%
\subsection{The SVEJ Strategy and Our Implementation}
\label{sec:svej-implementation}

The SVEJ strategy~\cite{Carrasco:2025bct} targets DVs inside the inner detector. It begins with the ATLAS emerging-jet (EJ) trigger~\cite{ATLAS:2025bsz}, which requires a large-radius ($R=1.0$) jet with $p_T>200\GeV$, $|\eta|<1.8$, and a prompt-track fraction (PTF) below $0.08$. It then requires at least three DVs, each with at least three tracks of $|d_0|>0.1$~mm, in a fiducial volume of the inner detector, $\rho<300$~mm and $|z|<300$~mm and more than $1$~mm from any pixel layer. Each of these vertices must contain a track with $|d_0/z_0|>0.25$ and one with $|d_0|>3$~mm.\footnote{Table~3 of~\cite{Carrasco:2025bct} lists the first of these as $|d_0/z_0|<0.25$. We follow the text of its Sec.~4.2, which gives $>0.25$ and is consistent with the small effect of this requirement in that table.} Each vertex must also satisfy $m_\text{DV}/\Delta R_\text{max}>4\GeV$ and $\Sigma p_T>10\GeV$, where
$m_\text{DV}$ is the invariant mass of its tracks, $\Delta R_\text{max}$ is the largest angular separation between two tracks, and $\Sigma p_T$ is the scalar sum of their transverse momenta. Finally, no two vertices may lie closer than $d_{vv}=1.5$~mm in the transverse plane. \Cref{t.svejCutflow} lists the full sequence.
%We apply every one of these requirements to the tracks of \cref{sec:svej-signature}.

The PTF of a large-radius jet is the scalar sum of the $p_T$ of the prompt tracks within $\Delta R<1.2$ of the jet axis, divided by the jet $p_T$. The transverse impact parameter of a track produced at $(x_0,y_0)$ with transverse momentum $(p_x,p_y)$ is
\begin{equation}
  d_0 = \frac{|x_0\,p_y - y_0\,p_x|}{p_T}~,
  \label{eq:dxy}
\end{equation}
which we smear with the resolution $\sigma_{d_0}$ of \cref{sec:svej-signature}. A track counts as prompt if $|d_0|/\sigma_{d_0}<2.5$ and $|z_0|<10$~mm. Note that a displaced track can still appear prompt. If it is emitted close to the flight direction of the glueball, its extrapolation passes close to the beam line and its impact parameter is small, however far from the beam the decay occurred (\cref{fig:dxy}). The experiment classifies such tracks as prompt, which increases the PTF of jets from
glueballs that decay near the beam line.

%%%%%%%%%%%%%%%%%%%%%%%%
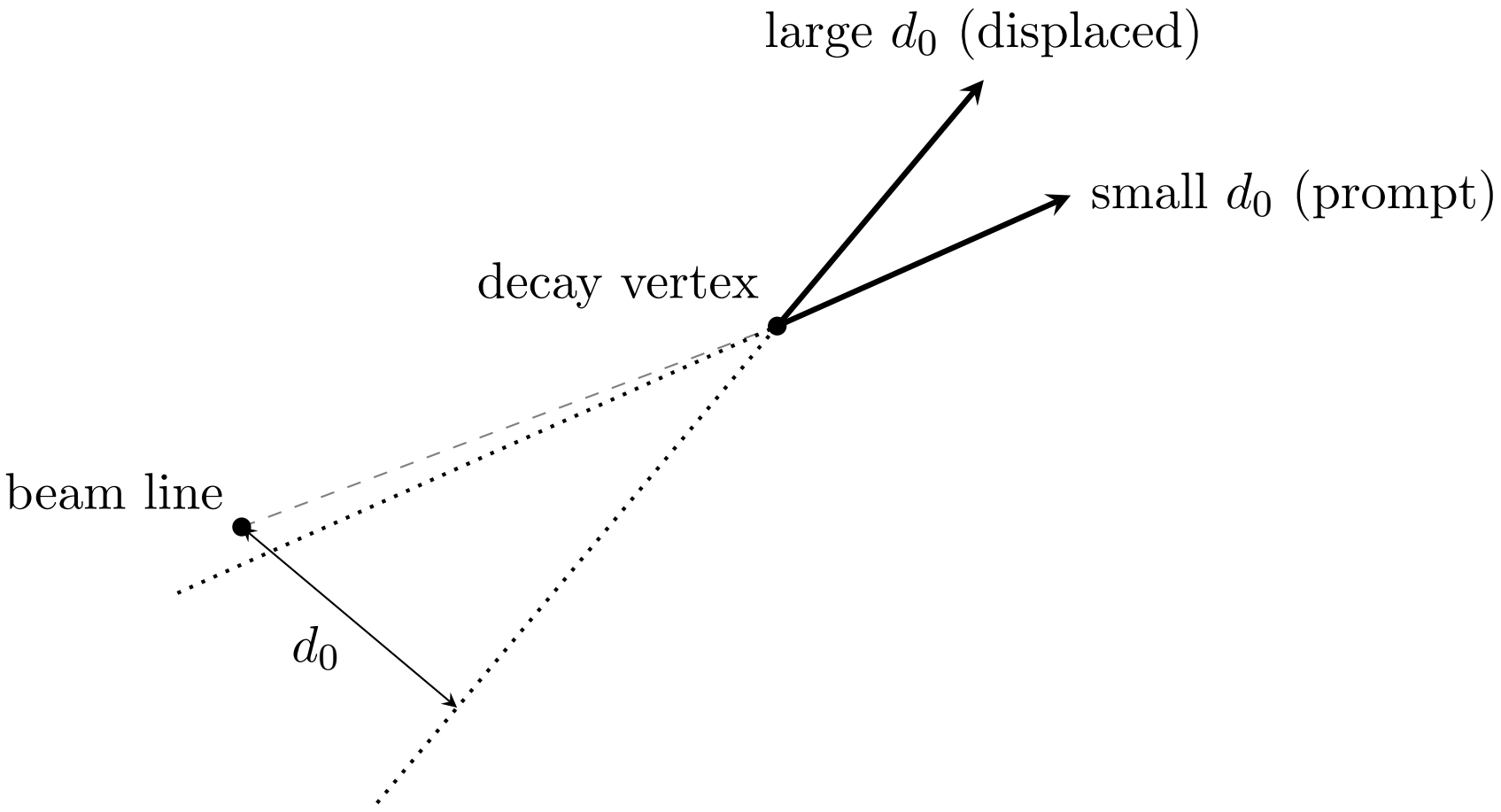
\begin{figure}[htpb]
  \centering
  \begin{tikzpicture}[scale=1,>=stealth]
    \coordinate (O) at (0,0);
    \coordinate (V) at (4,1.5);
    \coordinate (A) at ($(V)+(24:2.4)$);
    \coordinate (B) at ($(V)+(50:2.4)$);
    \coordinate (PA) at ($(V)!(O)!(A)$);
    \coordinate (PB) at ($(V)!(O)!(B)$);
    \draw[gray,dashed] (O)--(V);
    \draw[dotted,thick] ($(PA)!-0.15!(V)$)--(V);
    \draw[dotted,thick] ($(PB)!-0.25!(V)$)--(V);
    \draw[->,very thick] (V)--(A) node[right]{small $d_0$ (prompt)};
    \draw[->,very thick] (V)--(B) node[above]{large $d_0$ (displaced)};
    \draw[<->] (O)--(PB) node[midway,below left=-2pt]{$d_0$};
    \fill (O) circle (2pt) node[above left]{beam line};
    \fill (V) circle (2pt) node[above left]{decay vertex};
  \end{tikzpicture}
  \caption[Impact parameter of tracks from a displaced decay.]{\label{fig:dxy}
  The transverse impact parameter of \cref{eq:dxy}, in the plane transverse to the beam. The line of flight of each track is extended back from its production point (dotted), and $d_0$ is its closest distance to the beam line. A track emitted close to the flight direction of the glueball (dashed) has a small $d_0$ wherever the vertex is, and one emitted at a large angle does not.}
\end{figure}
%%%%%%%%%%%%%%%%%%%%%%%%

The glueballs in our scenario decay mostly to $b\bar b$. A single decay therefore produces tracks at the glueball decay point and at the decay points of the $B$ and $D$ hadrons, which travel a few millimeters. At the benchmark point, $60\%$ of the displaced tracks start more than $1$~mm from the glueball decay point. Grouping tracks whose production points lie within $0.1$~mm of one another, as~\cite{Carrasco:2025bct} does, splits each of our glueball decays into several vertices with fewer tracks. The ATLAS displaced-vertex reconstruction~\cite{ATLAS:2017tny} handles this by merging vertices that lie within $1$~mm of each other, and we follow it. Tracks with $|d_0|>0.1$~mm are grouped when their production points are within $0.1$~mm of each other. Groups whose centroids are closer than $1$~mm are then merged until no such pair remains, and each vertex sits at the centroid of its tracks. The algorithm uses only where the tracks were produced, not which glueball they came from.

For light-quark decays, as in the benchmark of~\cite{Carrasco:2025bct}, almost all displaced tracks start at the decay point, and the merging changes the efficiency by less than $2\%$. For our signal it raises the efficiency at the benchmark point from $0.19$ to $0.29$. ATLAS also merges more distant vertices when they agree within the uncertainties of the vertex fit, which we do not model. Merging at $3$~mm instead gives $0.38$, but then $5\%$ of the selected vertices combine tracks from different glueballs.

%%%%%%%%%%%%%%%%%%%%%%%%
\begin{figure}[htpb]
  \centering
  \includegraphics[width=0.495\textwidth]{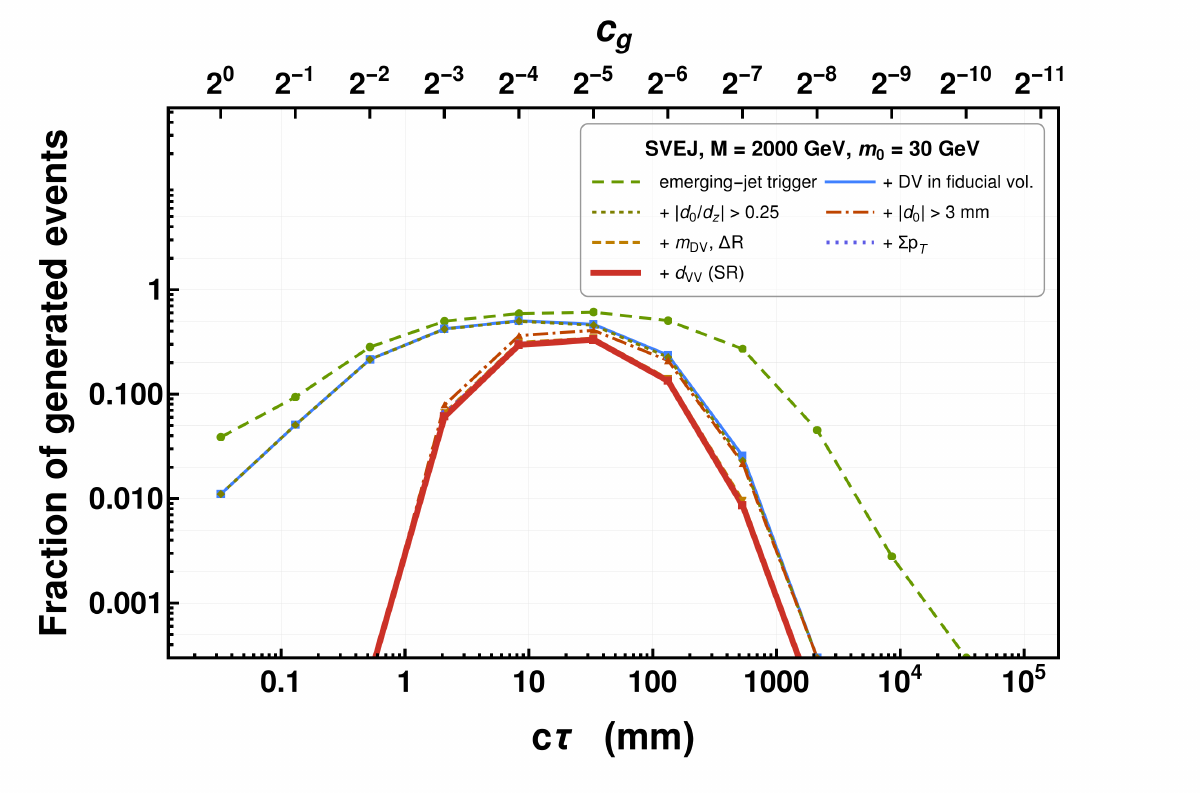}\hfill
  \includegraphics[width=0.495\textwidth]{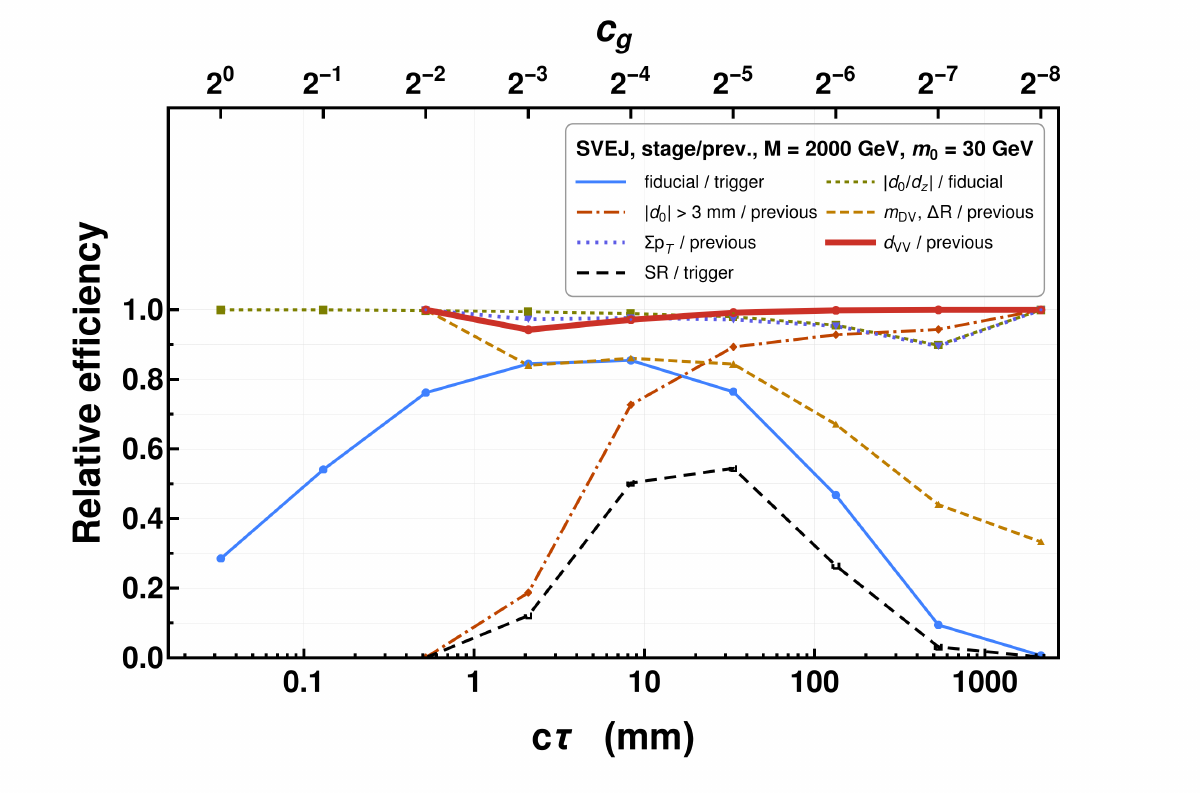}
  \caption[Cutflow for the SVEJ selection.]{\label{fig:cutflow_SVEJ}
  Fraction of events that survive each successive SVEJ requirement (left) and the efficiency of each requirement relative to the previous one (right), as
  functions of $\zpp$ proper decay length at $M=2000\GeV$ and $m_0=30\GeV$.}
\end{figure}
%%%%%%%%%%%%%%%%%%%%%%%%

Figure~\ref{fig:cutflow_SVEJ} shows the SVEJ cutflow across the full range of decay lengths at $M=2\TeV$. The selection is efficient only in a limited window of decay length. Below $c\tau\sim1$~mm the decays are too close to the beam line for their tracks to pass the displacement requirements, and beyond $c\tau\sim1$~m the glueballs leave the inner detector before decaying. Between those limits the cumulative efficiency reaches about $0.3$ for $c\tau\approx10$--$30$~mm, roughly six and twenty times above the peaks of the MS 2-DV and CalRatio searches at the same point. Unlike in the searches of \cref{fig:cutflows}, no single requirement dominates the loss. After the trigger, the $|d_0|>3$~mm requirement removes $22\%$ of the remaining events at the benchmark point, the $m_\text{DV}/\Delta R_\text{max}$ and $d_{vv}$ requirements $14\%$ and $15\%$, and the others less than $10\%$ each.

%%%%%%%%%%%%%%%%%%%%%%%%%%%%%%%%%%%%%%%%%%%%%%%%%%%%%%%%%%%%%%%%%%%%%%%%%
\subsection{Trigger Comparison}
\label{sec:dj-triggers}

In this section we compare the emerging-jet trigger with six alternatives. We evaluate each as a stand-alone efficiency, without vertex selection. As listed in \cref{t.triggers}, we compare three triggers on $\MET$ and $H_T$, with the thresholds
from the CMS trigger menu~\cite{CMS:2024zqs}, the emerging-jet trigger of
\cref{sec:svej-implementation}, a CMS displaced-jet trigger~\cite{CMS:2024xzb},\footnote{
  The trigger requires $H_T>430\GeV$ online, and the search requires $H_T>450\GeV$ offline~\cite{CMS:2024xzb}. We use the offline threshold.} and two ATLAS displaced-jet triggers~\cite{ATLAS:2024xna}, which we label DJ-A and DJ-B.
  
%%%%%%%%%%%%%%%%%%%%%%%%
\begin{table}[htpb]
  \centering
  \small
  \begin{tabular}{l|p{0.33\textwidth}|p{0.33\textwidth}}
    {\bf Trigger} & {\bf Jets and energy} & {\bf Tracks} \\
    \hline
    $\MET$         & $\MET>200\GeV$                & \textemdash \\
    $H_T$          & $H_T>1050\GeV$                & \textemdash \\
    $\MET$ + $H_T$ & $\MET>100\GeV$, $H_T>500\GeV$ & \textemdash \\
    EJ~\cite{ATLAS:2025bsz} & $R=1.0$ jet with $p_T>200\GeV$, $|\eta|<1.8$ & PTF $<0.08$ \\
    CMS DJ~\cite{CMS:2024xzb}  & $H_T>450\GeV$ and two jets with $p_T>40\GeV$, $|\eta|<2$
                   & $\le1$ per jet with $|d_0|<0.5$~mm and $|d_0|/\sigma_{d_0}<5$ \\
    ATLAS DJ-A~\cite{ATLAS:2024xna} & a jet with $p_T>180\GeV$ and a different jet with $p_T>140\GeV$
                   & $\ge3$ with $|d_0|>3$~mm and $\le1$ with $|d_0|<3$~mm \\
    ATLAS DJ-B~\cite{ATLAS:2024xna} & a jet with $p_T>180\GeV$ and two other jets with $p_T>50\GeV$
                   & one jet as for DJ-A but $\le2$ with $|d_0|<3$~mm, the other $\le1$ with $|d_0|<3$~mm
  \end{tabular}
  \caption[Trigger strategies compared.]{The seven triggers compared in
  \cref{sec:dj-triggers}. The last column gives requirements on jet tracks in the second column, and PTF is the prompt-track fraction of
  \cref{sec:svej-implementation}.}
  \label{t.triggers}
\end{table}
%%%%%%%%%%%%%%%%%%%%%%%%

The displaced-jet triggers classify a jet's tracks by their transverse impact parameter. We count tracks within $\Delta R<0.4$ of each jet. For the ATLAS triggers, a track with $|\eta|<2.4$ is prompt if $|d_0|<3$~mm and displaced otherwise. The CMS trigger treats $|d_0|<0.5$~mm as prompt and requires $|d_0|/\sigma_{d_0}<5$. The CMS $H_T$ is built from jets with $p_T>40\GeV$ and $|\eta|<2.5$. For DJ-A and DJ-B the $180\GeV$ jet must be a different jet from the displaced ones, since these triggers are designed for a jet from initial-state radiation recoiling against one or two displaced jets~\cite{ATLAS:2024xna}. In our events without ISR, which we use for this comparison, that jet must come from another glueball.

At the benchmark point, DJ-A accepts only $2\%$ of our events.
%although we use the same track definitions and impact-parameter smearing.
Requiring at most one prompt track sets this efficiency. Without the track requirements the same trigger accepts 25\% of our events (dashed curves in \cref{fig:triggers}). Of the jets that pass the kinematic requirements, $75\%$ have three displaced tracks but only $7\%$ have at most one prompt track. 
%Most of these prompt tracks are not from decays near the beam line. Of them, 
Of these prompt tracks, $94\%$ are produced more than $3$~mm from the beamline, and half between $10$ and $50$~mm. The decay products of boosted glueballs point nearly back to the beam line, often making their impact parameters less than $3$~mm. 

In short, the efficiency depends on which tracks are reconstructed. In the ATLAS trigger the prompt tracks come from standard tracking, which needs hits in the innermost pixel layers, and the large-radius tracking runs only on the remaining hits~\cite{ATLAS:2024xna}. If we only count prompt tracks from production points inside the innermost pixel layer ($33$~mm) DJ-A accepts 11\% of our events. With the boundary at one of the next three layers, between $50$ and $123$~mm, it accepts 4\% to 8\%. All of these lie well below the efficiency of $0.114$ found for this trigger in~\cite{Carrasco:2025bct}. Neither ISR\textemdash which changes the benchmark DJ-A efficiency by less than $5\%$\textemdash nor the decay flavor explains the difference. Decaying the same glueballs to light quarks gives $0.031$. Allowing the $180\GeV$ jet to be one of the displaced jets raises our value only to $0.04$. Since the result depends on tracking details that we cannot model, we do not rely on the displaced-jet triggers in what follows. The energy-based triggers also differ from~\cite{Carrasco:2025bct}, in the direction expected from our shower. A larger part of it is invisible, so the $\MET$ trigger accepts more of our events ($0.44$ against $0.38$) and the $H_T$ trigger fewer ($0.03$ against $0.06$).

%%%%%%%%%%%%%%%%%%%%%%%%
\begin{figure}[htpb]
  \centering
  \includegraphics[width=0.8\textwidth]{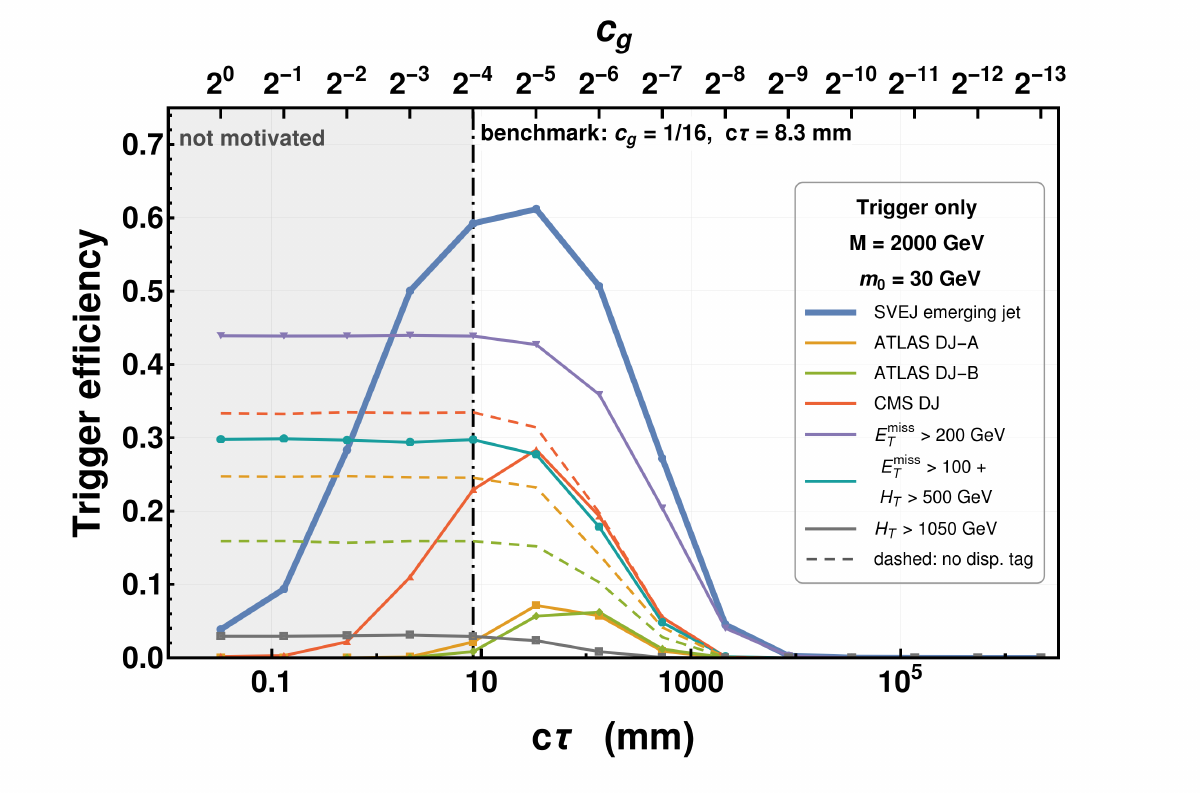}
  \caption[Trigger efficiencies versus decay length]{\label{fig:triggers}
  Stand-alone efficiency of seven trigger strategies as a function of the $\zpp$ proper decay length at $M=2000\GeV$ and $m_0=30\GeV$. The dashed curves show the three displaced-jet triggers without their track requirements. The vertical dash-dotted line marks the benchmark coupling, $c_g=1/16$, where $c\tau=8.3$~mm, and the gray region, $c_g>1/16$, lies above the range that we treat as motivated.}
\end{figure}
%%%%%%%%%%%%%%%%%%%%%%%%

Figure~\ref{fig:triggers} shows these efficiencies as functions of $c\tau$ at
$M=2000\GeV$ and $m_0=30\GeV$. The $\MET$ and $H_T$ triggers are flat until the decays begin to fall outside the calorimeter and then drop away, while the emerging-jet and displaced-jet triggers turn on only once the decays are displaced enough to suppress prompt tracks. At this mass the flat region lies below $c\tau\approx7$~mm, at couplings just above $c_g=1/16$, but for heavier glueballs couplings with $c_g\le1/16$ reach these short decay lengths. The emerging-jet and displaced-jet triggers peak at $c\tau\approx30$--$130$~mm, well above the $8.3$~mm
of the benchmark coupling, and the emerging-jet trigger has the highest peak. Over the parameter space with $c_g\le1/16$, the emerging-jet
trigger is typically at least as efficient as the alternatives. The $\MET>200\GeV$ trigger is efficient at decay lengths below about $7$~mm, where the decays look prompt. 
%The displaced-jet triggers are never the most efficient. 
Therefore, the emerging-jet trigger is the right choice for our glueball jet signal over most of the parameter space. Its limitation is at low bound-state mass. For $M\le400\GeV$ none of the seven triggers accepts any of our events without ISR, and with ISR they accept only events with a hard ISR jet, a point we return to in \cref{sec:svej-improvements}.

%%%%%%%%%%%%%%%%%%%%%%%%%%%%%%%%%%%%%%%%%%%%%%%%%%%%%%%%%%%%%%%%%%%%%%%%%
\subsection{Comparison and Validation}
\label{sec:validation}
\label{sec:svej-validation}

Before applying the SVEJ selection to our signal, we validate our implementation of it against the published cutflow of~\cite{Carrasco:2025bct}. We compare at a benchmark point where the quantities that set the collider kinematics coincide as
closely as our model allows. We set the bound-state mass equal to their mediator mass, $M=m_{Z'}=2\TeV$, and the glueball mass equal to their pion mass, $m_0=m_{\pi^0}=30\GeV$. The proper decay lengths are also close, $c\tau\approx8.3$~mm at $c_g=1/16$ against their $10$~mm. The confinement structure cannot be matched, since $m_0/\Lambda'\approx 6.8$ is fixed in our model while their benchmark has $m_{\pi^0}/\Lambda'=0.6$. This means that the confinement scale for the pions is about an order of magnitude larger than for the glueballs. This affects the showering and hadronization in ways that are beyond the scope of this validation, so we do not expect perfect agreement between the two results.

Efficiencies are computed from detector geometry, decay kinematics, and the
hadronization of the decays into tracks. We do not model the efficiency of track and vertex reconstruction, which we take to be $100\%$. Therefore, this comparison tests our implementation of the selection. The differences that remain can come from the two models or from the two implementations, and the light-quark decays below help separate them.

%%%%%%%%%%%%%%%%%%%%%%%%
\begin{table}[htpb]
  \centering
  \setlength{\tabcolsep}{5pt}
  \begin{tabular}{l|ccc|ccc}
    & \multicolumn{3}{c|}{$M=m_{Z'}=2\TeV$} & \multicolumn{3}{c}{$M=m_{Z'}=1\TeV$} \\
    {\bf Cutflow} & {\bf SVEJ}~\cite{Carrasco:2025bct} & \multicolumn{2}{c|}{\bf This work}
                  & {\bf SVEJ}~\cite{Carrasco:2025bct} & \multicolumn{2}{c}{\bf This work} \\
                  & & $u\bar u$ & $b\bar b$ & & $u\bar u$ & $b\bar b$ \\
    \hline
    EJ trigger                           & $0.5500$ & $0.6318$ & $0.5926$ & $0.1848$ & $0.3011$ & $0.2445$ \\
    $N_\text{DV}\ge3$ ($\ge3$ trks) in FV & $0.4733$ & $0.5703$ & $0.5453$ & $0.1172$ & $0.2469$ & $0.2144$ \\
    1 trk, $|d_0/z_0|>0.25$              & $0.4712$ & $0.5646$ & $0.5413$ & $0.1159$ & $0.2416$ & $0.2114$ \\
    1 trk, $|d_0|>3$~mm                  & $0.3524$ & $0.4337$ & $0.4239$ & $0.0700$ & $0.1578$ & $0.1480$ \\
    $m_\text{DV}/\Delta R_\text{max}>4\GeV$ & $0.3387$ & $0.4134$ & $0.3664$ & $0.0658$ & $0.1468$ & $0.1191$ \\
    $\Sigma p_T^\text{DV}>10\GeV$         & $0.3366$ & $0.4111$ & $0.3400$ & $0.0652$ & $0.1457$ & $0.1073$ \\
    $d_{vv}>1.5$~mm                      & $0.3322$ & $0.3978$ & $0.2882$ & $0.0646$ & $0.1400$ & $0.0887$
  \end{tabular}
  \caption[SVEJ cutflow comparison at the benchmark point.]{Cumulative SVEJ efficiencies at $m_0=m_{\pi^0}=30\GeV$ for two parent masses. The SVEJ columns are Table~3 of~\cite{Carrasco:2025bct}. The $b\bar b$ columns are our signal, and the $u\bar u$ columns use the same events with every glueball decaying to $u\bar u$.}
  \label{t.svejCutflow}
\end{table}
%%%%%%%%%%%%%%%%%%%%%%%%

\Cref{t.svejCutflow} compares the two cutflows. To separate our implementation of the selection from the differences between the two models, the table also shows our events with every glueball decaying to light quarks, like the dark pions of~\cite{Carrasco:2025bct}. The decay positions and momenta are unchanged.

With light-quark decays, the requirements that act on the vertices keep nearly the same fraction of events as in~\cite{Carrasco:2025bct} at both masses. Once the decays match, these requirements depend mostly on how each long-lived particle decays, so their agreement tests our implementation.

The differences that remain are in the emerging-jet trigger and the three-vertex requirement, which depend on the whole event. Our showers contain more long-lived particles per event, which makes three accepted vertices easier to find, especially for the sparser events of a lighter parent. The different confinement structure also changes the prompt activity that the emerging-jet trigger responds to. Both effects are larger at $1\TeV$, where our light-quark efficiency is about twice the published one.

Decays to $b\bar b$ lower our efficiency by about a third relative to light-quark decays, mostly through the requirements on each vertex. In a $b$-quark decay, neutrinos and charged leptons carry part of the energy, and the remaining tracks start at the decay points of several $B$ and $D$ hadrons. We conservatively do not count the charged leptons as tracks. The tracks in a vertex therefore have a smaller invariant mass, and more vertices fail the $m_\text{DV}/\Delta R_\text{max}$ requirement. A vertex also often contains only some of the glueball's tracks, so its $\Sigma p_T$ is more likely to fall below $10\GeV$. Grouping tracks only within $0.1$~mm, without the merging, would make these losses much larger, lowering our final efficiency to $0.19$ at $2\TeV$ and $0.05$ at $1\TeV$. At $2\TeV$ the loss from $b$-quark decays outweighs the gain from the shower, and our final efficiency is about $13\%$ below the published one. At $1\TeV$ the gain is larger, and ours stays above it.

The $d_{vv}$ requirement causes the largest of these losses, but not because our events have more vertices. Of our events that reach this requirement, $67\%$ have at least four vertices and $41\%$ at least five, against $63\%$ and $34\%$ with light-quark decays. Instead, $91\%$ of the vetoed events contain two vertices from the same glueball decay. In about half of these, a $B$ or $D$ hadron decays far enough from the glueball decay point that its vertex is not merged with the glueball's. In the other half, a $B$ hadron and its $D$ daughter form two vertices a few millimeters out along the same direction. Vertices are merged according to their distance in three dimensions, while $d_{vv}$ is measured in the transverse plane, so half of these pairs are more than $1.5$~mm apart and still fail the requirement.

%%%%%%%%%%%%%%%%%%%%%%%%%%%%%%%%%%%%%%%%%%%%%%%%%%%%%%%%%%%%%%%%%%%%%%%%%
\subsection{Discovery Reach}
\label{sec:svej-reach}

To assess discovery we combine the selection efficiency with the production rate and the
integrated luminosity. For each grid point the expected
number of selected events is
\begin{equation}
  N(M,m_0,c_g) = \sigma\!\left(pp\to\su_R\subar_R\right)
  \BR\!\left(\Psi_0\to g'g'\right)\Lum\,
  \varepsilon_\text{SVEJ}(M,m_0,c_g)~,
  \label{eq:expected-events}
\end{equation}
with $\Lum = 3000\ifb$ for the HL-LHC and $\varepsilon_\text{SVEJ}$ the
efficiency of the SVEJ selection. The matched samples include events with and without an ISR jet, so $\sigma$ is the inclusive cross section. The efficiency assumes full track and vertex reconstruction and is therefore more likely to overestimate than to underestimate the true one. The cross section is electroweak Drell--Yan production of the squirk pair. The branching ratio into hidden gluons is near unity across the grid, as shown in \cref{fig:BRs_Psi0}.

We quantify the significance with the Asimov formula~\cite{Cowan:2010js},
\begin{equation}
  Z = \sqrt{2\left[\left(N+B\right)\ln\!\left(1+\frac{N}{B}\right)-N\right]}~,
  \label{eq:asimov}
\end{equation}
where $B$ is the number of background events expected in $3000\ifb$. Since simulating the
background for this search is beyond our scope, we bracket it with two choices. A nearly background-free selection, $B=3$, requires $N=4.1$ for $2\sigma$ and $N=12.2$ for $5\sigma$, while a more pessimistic $B=100$ requires $N=20.7$ and $N=54.0$, respectively. We fix these counts at the full luminosity instead of scaling a background from a smaller data set. No measured background exists for this selection, and a search designed for the HL-LHC would choose its requirements to keep its background small with the full data set.

\begin{figure}[htpb]
  \centering
  \includegraphics[width=0.495\textwidth]{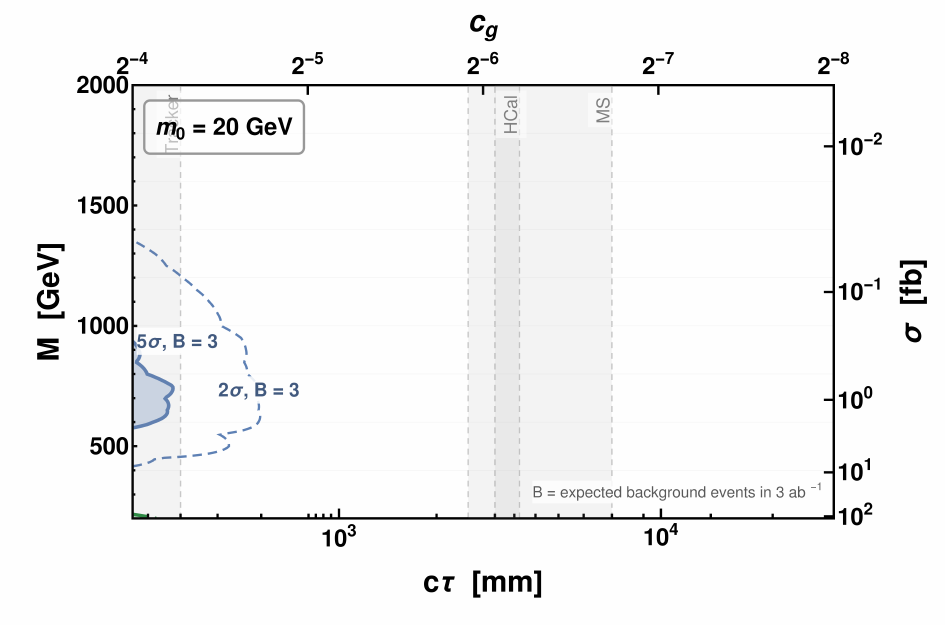}\hfill
  \includegraphics[width=0.495\textwidth]{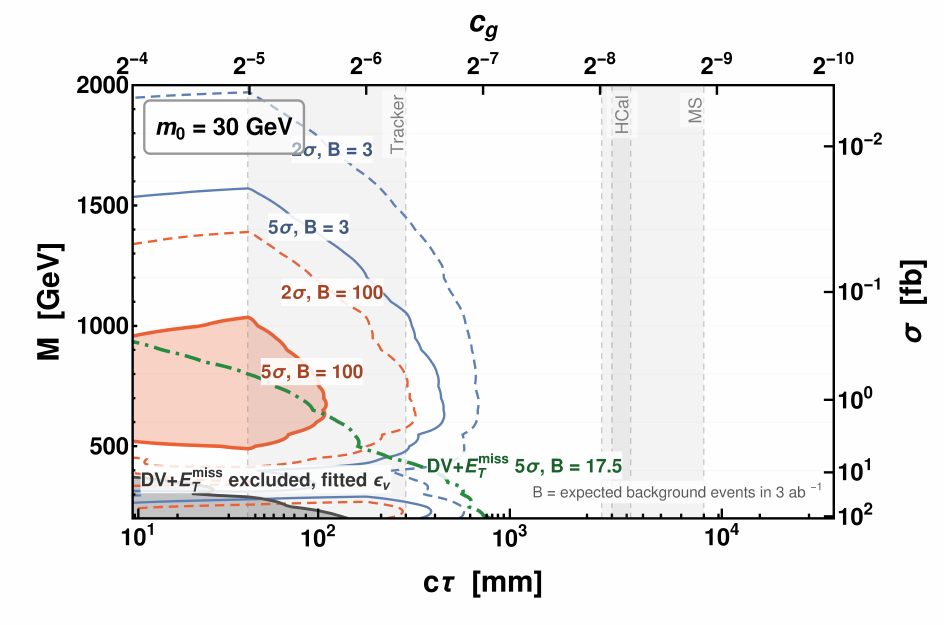}\\[0.5ex]
  \includegraphics[width=0.495\textwidth]{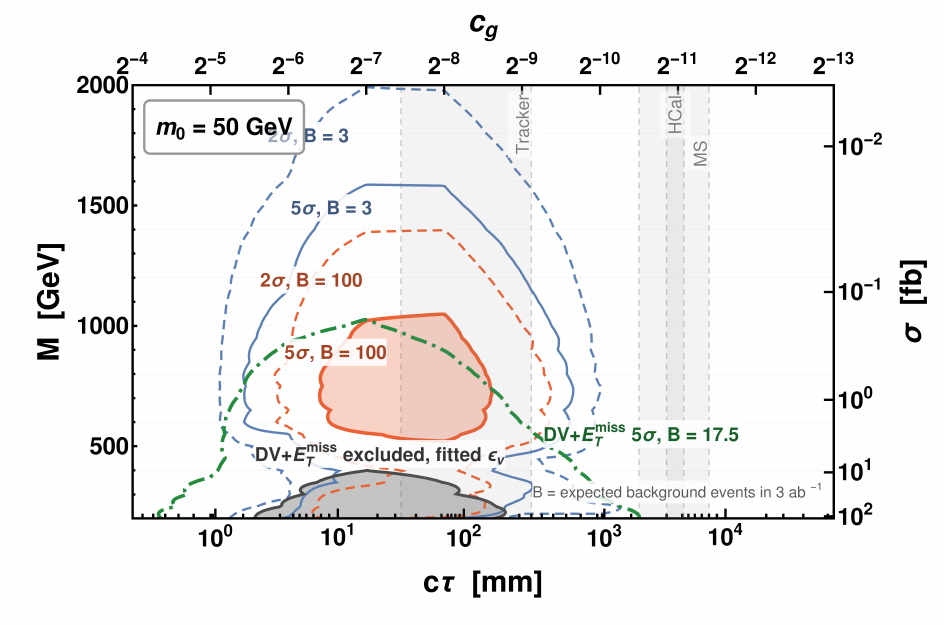}
  \caption[Discovery reach of the SVEJ search.]{\label{fig:reach_SVEJ}
  Projected discovery reach of the SVEJ selection at $3000\ifb$, including events with ISR, for
  $m_0=20\GeV$ (top left), $30\GeV$ (top right), and $50\GeV$ (bottom). The axes give the $\zpp$ proper decay length (bottom) or the coupling $c_g$ (top), and the bound-state mass $M$ (left) or its production cross section $\sigma$ (right). Solid and dashed contours enclose the $5\sigma$ and $2\sigma$ regions for $B=3$ (blue) and $B=100$ (red) expected background events. The shading fills the $5\sigma$ region for $B=100$, or for $B=3$ where the former is empty. The dark gray region is the estimated exclusion by the ATLAS DV$+\MET$ search (\cref{fig:dvmet}), and the green dash-dotted line encloses that search's estimated $5\sigma$ region at $3000\ifb$, with its background scaled to $17.5$ events. The vertical bands mark the radial extent of the inner tracker, HCal, and MS on the proper-decay-length axis, as a reference scale. The boost of the glueballs moves their decays outward.}
\end{figure}
%%%%%%%%%%%%%%%%%%%%%%%%

Figure~\ref{fig:reach_SVEJ} shows the resulting reach for the SVEJ strategy at three
representative glueball masses. We find that at $m_0=30\GeV$ the search reaches $5\sigma$ for
bound-state masses up to $M\approx1.0\TeV$ under the pessimistic background
assumption, and up to $M\approx1.6\TeV$ if the selection is nearly background-free.
The sensitive band in decay length runs from below $10$~mm out to a few hundred
millimeters, which is the range over which the boosted glueballs decay inside the
inner detector. The reach at $m_0=50\GeV$ is
similar in mass, extending to $M\approx1.0\TeV$ at $5\sigma$ with $B=100$, but it
covers a much wider range of couplings. The reach at $m_0=20\GeV$ is smaller and
confined to the largest couplings we consider. Only the nearly background-free
selection reaches $5\sigma$, for $M\approx600$--$900\GeV$. For fixed $c_g$, lighter glueballs are longer-lived, so the decay lengths that populate the tracker are only reached near $c_g=1/16$, and the accessible region shrinks accordingly.

For $B=100$ the $5\sigma$ region begins at $M\approx500$--$550\GeV$. This lower edge is
set by the emerging-jet trigger rather than by the cross section. The trigger demands a large-radius jet with $p_T>200\GeV$, and below roughly
$500\GeV$ the hidden shower alone does not supply enough visible transverse momentum. At the benchmark coupling and $m_0=30\GeV$ the efficiency falls from $0.27$ at $M=2\TeV$ to $0.004$ at $M=500\GeV$ and $0.0007$ at $M=400\GeV$. Below about
$450\GeV$ the only events that pass are those in which a hard ISR jet boosts the hidden
shower (\cref{sec:svej-signature}). Because the cross section is large there, they
still give $9$ to $40$ expected events at $M=200$--$400\GeV$ for $m_0=30\GeV$,
and $25$ to $42$ at $M=200$--$450\GeV$ for $m_0=50\GeV$. For a nearly background-free
selection this extends the $5\sigma$ region down to $M=200\GeV$ for both, but only in thin bands of coupling. At $m_0=30\GeV$, ISR also raises the yield where the trigger turns on, by up to a factor of four at $M=450\GeV$, while above $M\approx650\GeV$ it changes the yield by less than $10\%$.
%These parts of the regions rest on $3$ to $30$ simulated events per mass. 
Without ISR the efficiency is zero for
$M\le400\GeV$, and the $5\sigma$ regions for $B=3$ begin at $M=500\GeV$ for both glueball masses. At $m_0=20\GeV$ ISR moves the $5\sigma$ region down by only about $50\GeV$.

The upper edge, in contrast, is set by the cross section. The efficiency rises with $M$
throughout the range, since the emerging-jet trigger is easier to satisfy and a heavier bound state produces more glueballs per event and sends fewer of them forward, out of the inner detector (\cref{fig:glueballs}), while the production cross section falls steeply. The expected yield peaks in between, at about $70$ events for $M\approx650$--$800\GeV$ for the benchmark coupling and
$m_0=30\GeV$, and it falls below five events above $M\approx1.9\TeV$.

Without the merging of nearby vertices, grouping tracks only within $0.1$~mm as in~\cite{Carrasco:2025bct}, the reach would be smaller. At $m_0=30\GeV$ the upper edge of the $5\sigma$ region for $B=3$ would move down from $1.6$ to $1.4\TeV$, and for $B=100$ the $5\sigma$ region would shrink from $M\approx550$--$1050\GeV$ to $700$--$800\GeV$. These comparisons use our events without ISR, which changes the yield at these masses by only a few percent.

The gray region and green line of \cref{fig:reach_SVEJ} compare this reach with our estimate for
the ATLAS search for a displaced vertex with $\MET$. The two searches cover different $M$ over a similar range of decay lengths. The $\MET$ search relies on the recoil against ISR and is strongest at low masses, where the cross section is large and the
emerging-jet trigger is inefficient. With $137\ifb$ its estimated exclusion reaches
about $M=370$ and $400\GeV$ for $m_0=30$ and $50\GeV$. Our $3000\ifb$ estimate reaches
$5\sigma$ up to $M\approx930\GeV$ and $1.0\TeV$. The SVEJ search has its lower edge at
$500$--$550\GeV$ for $B=100$, overlaps the $\MET$ search up to about $1\TeV$, and extends
the $5\sigma$ reach to $1.6\TeV$ if its background is small. At $m_0=20\GeV$ the
$\MET$ search gives no Run-2 exclusion and reaches $5\sigma$ only near $M=200\GeV$.
Both projections rest on assumed backgrounds, and for the $\MET$ search pileup at the
HL-LHC may raise the background faster than the luminosity.

%%%%%%%%%%%%%%%%%%%%%%%%%%%%%%%%%%%%%%%%%%%%%%%%%%%%%%%%%%%%%%%%%%%%%%%%%
\subsection{Improving the Sensitivity}
\label{sec:svej-improvements}

The reach shown in \cref{fig:reach_SVEJ} is limited in several ways, each of which points to a specific improvement strategy.
%The numbers in this paragraph use our events without ISR, which show what the hidden shower itself provides. 
First, the emerging-jet trigger
requires a large-radius jet with $p_T>200\GeV$, which the hidden shower (without ISR) cannot
supply for $M\lesssim450\GeV$. The other triggers of \cref{sec:dj-triggers} do no better. Including ISR only produces a few low-mass events that pass the trigger. Without trigger requirements, the vertex
selection alone keeps at most $0.2\%$, $6\%$, $20\%$, and $37\%$ of the events at $M=200$, $500$, $1000$, and $2000\GeV$ for $m_0=30\GeV$. Below $M\approx500\GeV$ both requirements therefore remove most of the signal.

Combining the emerging-jet trigger with the others discussed in Sec.~\ref{sec:dj-triggers} gains only $4$--$7\%$ % whether with the $\MET>200\GeV$ trigger alone or with all seven, 
because the emerging-jet trigger is most efficient wherever the vertex selection is efficient. Lowering the jet threshold is more effective. If we lower the $p_T$ cut to $150\GeV$ the efficiency rises by factors of $5.6$, $1.8$, and
$1.3$ at $M=500$, $700$, and $1000\GeV$ for $c_g=1/16$. The $5\sigma$ reach for $B=3$
without ISR extends down to $M=350\GeV$, and with a $100\GeV$ threshold to $M=250\GeV$. These numbers keep the
prompt-track requirement unchanged and, crucially, assume the same backgrounds. Estimating the background at this lower threshold is beyond our scope. A trigger on the displaced decays themselves, such as
the MS 1-DV search's trigger on a cluster of muon signals in the MS~\cite{ATLAS:2025pak}, does not help the
three-vertex selection. Three decays in the inner detector and one in the calorimeter
or the MS require incompatible decay lengths, and at $M=500\GeV$ fewer than $0.05\%$ of
events have both.

The second limitation is vertex multiplicity. Our events often contain more than the three required DVs, and a higher vertex requirement could be used to
suppress backgrounds. For $m_0=30\GeV$ and $c_g=1/16$, requiring
four (five) vertices keeps $63\%$ ($36\%$) of the three-vertex efficiency at $M=2\TeV$
and $49\%$ ($19\%$) at $1\TeV$. These fractions assume that every vertex is reconstructed. Each additional vertex brings another factor of the vertex-reconstruction efficiency, so they are upper values.

A third possibility concerns the invisible part of the shower. The heavier glueballs carry away missing energy
in every event, but the SVEJ selection does not use $\MET$. For $m_0=30\GeV$
the events that pass the selection at $c_g=1/16$ have a median $\MET$ of $166$ and
$245\GeV$ at $M=1000$ and $2000\GeV$, and requiring $\MET>100\GeV$ keeps $73\%$ and
$85\%$ of them. At high mass such a requirement could suppress backgrounds while keeping most of the signal. As \cref{sec:dj-triggers} showed, a $\MET$
trigger is also more efficient than the emerging-jet trigger at decay lengths below about $7$~mm, where the decays look prompt. There a search for prompt semi-visible jets could help, but the existing ones require masses above about $1.2\TeV$ (\cref{sec:monojet-bounds}).

A fourth limitation comes from large decay-length glueballs, which often decay in the calorimeters and the muon spectrometer. The searches of \cref{sec:llp-searches} require two decays in the same
subsystem. For $1$--$5$~m decay lengths, requiring two decays anywhere in the inner
detector, calorimeter, or MS accepts nearly twice as many events as requiring two in the same subsystem. Such combinations increase acceptance at meter-scale decay lengths, but are not effective at low $M$. As an example, one decay in the MS (to fire the muon-cluster trigger) together with
two inner-detector vertices is satisfied by only $0.004$--$0.06\%$ of events at
$M=200$--$400\GeV$ for $m_0=20\GeV$ and $c\tau\approx0.6$~m. 
%That is $12$ to $35$ events in $3000\ifb$ before the trigger efficiency, and at most about two once the published efficiency of that trigger is applied as in \cref{sec:atlas-results}.

Finally, low masses can be reached with ISR, as discussed in \cref{sec:dvmet-search}. Consider a trigger that requires $\MET>200\GeV$
%, which the $\MET$ trigger of \cref{sec:dj-triggers} selects, 
and at least one DV that passes the SVEJ vertex requirements. In $3000\ifb$ this keeps about $1900$ and $460$ events at $M=200$ and $500\GeV$, against $70$ and $60$ for the SVEJ selection with the same ISR. If vertex reconstruction removes a factor of four to five, as in our estimate for the ATLAS search of \cref{sec:dvmet-search}, about $390$ and $120$ events remain. That leads to $5\sigma$ sensitivity up to $M\approx1\TeV$ for a background of $17.5$ events, the ATLAS background scaled to $3000\ifb$, and up to about $1.2\TeV$ for $B=3$. This background is only a reference, since the selection requires fewer tracks per vertex than the ATLAS search, and its own background at the HL-LHC is not known. Above $1\TeV$ the selection keeps only $1.5$ to $2$ times as many events as SVEJ, so it complements the SVEJ search below $1\TeV$, where the emerging-jet trigger is inefficient.

%%%%%%%%%%%%%%%%%%%%%%%%%%%%%%%%%%%%%%%%%%%%%%%%%%%%%%%%%%%%%%%%%%%%%%%%%
\section{Conclusion}
\label{sec:conclusion}

New physics may be hiding in plain sight at the LHC, just waiting for novel discovery strategies. Searches for long-lived particles and hidden-sector showers are a growing part of the effort to discover less familiar dynamics. Many realizations of neutral naturalness predict hidden sectors with their own confining dynamics. Often, these include new quirky states within reach of the LHC. 

In this article we studied the
electrically neutral squirk bound state whose decay into hidden-sector gluons produces a shower of hidden glueballs. The lightest of these decay to SM particles at macroscopic distances, while the heavier ones escape the detector unseen. In short, each event contains semi-visible emerging jets, which differ qualitatively from those of the dark-pion model of~\cite{Carrasco:2025bct}. We have shown that existing searches have limited sensitivity to this signal. An exception is the ATLAS search for a displaced vertex and missing energy, which we estimate excludes part of the parameter space below a bound-state mass of $M\approx350\GeV$. With $3000\ifb$ it may reach masses of order $1\TeV$. Higher masses and other parameter values require complementary strategies.

Searches designed around vertices in the calorimeter and MS accept less than a tenth of the produced signal. Once trigger and reconstruction efficiencies are included, only the MS two-vertex search retains any sensitivity, for $M\lesssim300\GeV$ and meter-scale decay lengths, where the emerging-jet trigger is less effective.

Adapted to glueball jets, the SVEJ selection of~\cite{Carrasco:2025bct} does much better. Our implementation merges the nearby vertices into which $b$-quark decays split, and accepts up to about $30\%$ of the signal. For glueball masses of $30$ to $50\GeV$, a search of this kind could discover squirk bound states at the high-luminosity LHC with masses from about $500\GeV$ up to $1.6\TeV$ if its background is small, and up to about $1\TeV$ if it is moderate. We encourage the experimental collaborations to consider SVEJ searches which may be the strategy for discovering certain well-motivated solutions to the hierarchy problem.

The reach is limited by the threshold of the emerging-jet trigger at low $M$, and by the inner-detector fiducial volume at both high and low $c\tau$. Lowering the jet threshold of the emerging-jet trigger from $200$ to $150\GeV$ might extend the discovery reach down to about $M=350\GeV$ without relying on ISR. Beyond that, a strategy designed for this signal could require more vertices to suppress backgrounds at high mass, use the missing energy of the shower together with initial-state radiation to reach the low masses, or combine decays in different parts of the detector at meter-scale decay lengths. We leave the development of such a
strategy to future work, and expect that continued effort along these lines will yield additional ways for the LHC to discover natural squirk bound states.

%%%%%%%%%%%%%%%%%%%%%%%
\section*{Acknowledgments}
We are grateful to David W. Miller, Ian Dyckes, Abner Soffer, and Laura Jeanty for valuable conversations. The research of J.F., C.T., and C.B.V. was supported in part by the National Science Foundation under Grant No. PHY-2210067. 

\appendix

%%%%%%%%%%%%%%%%%%%%%%%%%
\section{Decay Widths of \texorpdfstring{$\Psi_0$}{Psi0}}
\label{app:widths}

This appendix collects the leading-order decay widths of the $\Psi_0$
ground state, which give the branching ratios of \cref{fig:BRs_Psi0} and the rates
compared with resonance searches in \cref{sec:resonance-bounds}. They are the widths
of scalar stoponium~\cite{Martin:2008sv,Batell:2015zla}, with QCD replaced by the
hidden SU(3) and the stop by the up-type squirk. Appendix~D of~\cite{Cheng:2018gvu}
makes the same adaptation for bound states of hidden-colored scalars. For a ground
state of mass $M$ decaying into particles $i$ and $j$,
\begin{align}
  \Gamma(\Psi_0\to ij)&=\frac{3}{32\pi^2(1+\delta_{ij})}\frac{|R(0)|^2}{M^2}\,
  \beta_{ij}\sum|\mathcal{M}_{ij}|^2~,
  \label{e.width_general}\\
  \beta_{ij}&=\sqrt{\left(1-\frac{m_i^2+m_j^2}{M^2}\right)^2-\frac{4m_i^2m_j^2}{M^4}}~,
  \label{e.velBeta}
\end{align}
where $\sum|\mathcal{M}_{ij}|^2$ is the spin-summed squared amplitude for
$\su_1\subar_1\to ij$ at threshold, $\delta_{ij}=1$ for identical particles and $0$
otherwise, and $R(0)$ is the radial wavefunction at the origin. The ground state is
Coulombic, with potential $-C_2\alpha'/r$, $C_2=4/3$, and reduced mass $M/4$, so
\begin{equation}
  |R(0)|^2=\frac{4}{a_0^3}=\frac{4}{27}\,\alpha'^3M^3~,
  \label{e.R0}
\end{equation}
with $\alpha'$ evaluated at the inverse Bohr radius $a_0^{-1}=\alpha'M/3$~\cite{Forsyth:2025wks}. The quantity
$|R(0)|^2$ sets the total width, and therefore the annihilation time of
\cref{sec:glueballs}, but cancels in branching ratios.

Hidden gluons and photons couple to the squirks independently of their chirality, leading to
\begin{align}
  \Gamma(g'g')&=\frac{4\alpha'^2}{3}\frac{|R(0)|^2}{M^2}~,
  \label{e.width_gg}\\
  \Gamma(\gamma\gamma)&=6Q^4\alpha^2\frac{|R(0)|^2}{M^2}~,
  \label{e.width_pp}
\end{align}
where $Q=2/3$ is the electric charge of the up-type squirk. For
\cref{fig:BRs_Psi0} we evaluate $\alpha'$ in \cref{e.width_gg} at the scale $M$, by
two-loop running from its value at $m_0$, so the branching ratios depend on $m_0$
through $\Gamma(g'g')$. We take $\alpha=1/128$ and $s_W^2=0.231$.

The $Z$ couples to a squirk with weak isospin $T^3$ and charge $Q$ with strength
$(g/c_W)\,g_Z$, where $c_W\equiv\cos\theta_W$ and
\begin{equation}
  g_Z\equiv T^3-Q\,s_W^2~,
  \label{e.gZ}
\end{equation}
with $T^3=1/2$ for $\su_L$ and $T^3=0$ for $\su_R$. In the two limits of
\cref{sec:neutral-motivation},
\begin{align}
  \Gamma(Z\gamma)&=\frac{3\alpha g^2}{\pi c_W^2}\,Q^2g_Z^2
  \left(1-\frac{m_Z^2}{M^2}\right)\frac{|R(0)|^2}{M^2}~,
  \label{e.width_zp}\\
  \Gamma(ZZ)&=\frac{3g^4}{8\pi^2c_W^4}\,g_Z^4\,\beta_{ZZ}
  \left[1+\frac{2m_Z^4}{\left(M^2-2m_Z^2\right)^2}\right]\frac{|R(0)|^2}{M^2}~.
  \label{e.width_zz}
\end{align}
The $ZZ$ amplitude has a contact term and $t$-channel squirk exchange. For longitudinal
$Z$ bosons each grows with $M$, but the growth cancels in the sum, leaving the second
term in the bracket. For a mixed
state $\su_1$, \cref{e.width_zp} holds with $T^3\to T^3\cos^2\theta_u$~\cite{Martin:2008sv},
while the $ZZ$ and $W^+W^-$ widths also receive exchanges of the heavier eigenstate. Our
analysis uses only the two limiting cases.

Right-handed squirks do not couple to the $W$, so $\Gamma_R(W^+W^-)=0$. For $\Psi_{0,L}$
the amplitude has a contact term and $t$-channel exchange of the doublet partner
$\sd_L$, and
\begin{equation}
  \Gamma_L(W^+W^-)=\frac{3g^4}{128\pi^2}\,\beta_{WW}\left[2+
  \left(\frac{2m_W^2-\Delta(M-\Delta)\left(M^2-2m_W^2\right)/m_W^2}
  {M^2-2m_W^2-2\Delta(M-\Delta)}\right)^2\right]\frac{|R(0)|^2}{M^2}~,
  \label{e.width_ww}
\end{equation}
where $\Delta\equiv m_{\su_L}-m_{\sd_L}$. The $D$-terms of \cref{sec:neutral-motivation} give $m_{\su_L}^2-m_{\sd_L}^2\approx m_W^2\cos2\beta$,
so $\Delta\approx m_W^2\cos2\beta/M$. This splitting is the source of the $\tanb$ dependence in \cref{fig:BRs_Psi0}, and it vanishes at $\tanb=1$, where the bracket reduces to $2[1+2m_W^4/(M^2-2m_W^2)^2]$, the same form as for $ZZ$.

We take the coupling of the squirks to the Higgs to
be negligible. The width into $hh$ then vanishes, as do the $s$-channel Higgs
contributions to $W^+W^-$ and $ZZ$. For stoponium these contributions can
dominate~\cite{Martin:2008sv,Batell:2015zla}. Decay into SM fermions is also
negligible, because the $s$-channel $\gamma$ and $Z$ couple to the squirk pair through their
relative momentum, which vanishes for the $s$-wave state.

\bibliographystyle{JHEP}
\bibliography{BIB}{}

\end{document}